\documentclass[
    twocolumn,
    pra,
    aps,
    10pt,
    superscriptaddress
]{revtex4-2}

\usepackage{mathtools}
\usepackage{amssymb}
\usepackage{amsfonts}
\usepackage{graphicx}
\usepackage{xcolor}
\usepackage{booktabs}
\usepackage{hyperref}
\hypersetup{
    colorlinks=true,
    linkcolor=red,
    citecolor=blue,
    urlcolor=blue
}

\graphicspath{{./sensing_output/}}
\date{\today}

\begin{document}

\title{Quantum sensing with two-qubit beat revivals:
Tunable sensitivity via residual detuning}

\author{Onyango Stephen Okeyo}
\affiliation{Department of Physics and Materials Science,
Maseno University, Private Bag-40105, Maseno, Kenya}
\email{ookeyo@maseno.ac.ke; onyangostiv09@gmail.com}

\author{Joseph Akeyo Omolo}
\affiliation{Department of Physics and Materials Science,
Maseno University, Private Bag-40105, Maseno, Kenya}

\begin{abstract}
We analyze a quantum clock formed by two resonantly coupled qubits with the anisotropic exchange interaction $\hbar g\,\sigma_{1x}\sigma_{2y}$. The counter-rotating piece of the coupling retains a residual detuning $f=\omega/g$ even when the qubits are tuned to resonance. The single-qubit inversion then exhibits an exact two-frequency beat whose envelope period $\tau_p(f)$ depends only on this residual detuning. Differentiating the exact amplitudes yields a closed-form pure-state quantum Fisher information. Constraining the interrogation time to the revival produces the analytic working point $f_{\rm opt,QFI}=\sqrt{4\pi/T_2}$. The operational figure of merit is the classical Fisher information of a sampled inversion trace. Under a phenomenological depolarizing channel the mixed-state concurrence vanishes at this working point. Residual cross-Kerr shifts the revival period and favors moderate values of $f$. For always-on couplers that cannot be pulsed, the revival clock supplies a free-evolution probe of the counter-rotating coupling. The coherent dynamics, the pure-state quantum Fisher information, and the pure-state concurrence follow from the exact solution of the four-dimensional Hamiltonian.
\end{abstract}

\maketitle

\section{Introduction}
A quantum sensor is a controlled quantum system whose coherent evolution depends sharply on an external parameter, and from which that parameter can be inferred by measuring a suitable observable \cite{Degen2017, Pezze2018, Giovannetti2011, Paris2009}. The modern catalog includes nitrogen-vacancy centers, trapped ions, superconducting circuits and cold atoms \cite{Taylor2008, Budker2007, Blais2021, Leibfried2003}. What these platforms share is a common operational logic: prepare a state that accumulates parameter-dependent phase or amplitude, let it evolve for a time set by the coherence budget, and convert the evolved state into an estimate.

Two broad strategies dominate the literature. The first is interferometric: a superposition of energy eigenstates acquires a relative phase $\phi=\Delta E\,t/\hbar$, and a subsequent recombination maps $\phi$ onto a population. Ramsey spectroscopy is the archetype \cite{Ramsey1950, Berman2011}. The second is dynamical: one uses an internal timescale of the many-body evolution (a gap closing, a revival, a critical slowing down) as the clock, and reads the parameter from that timescale \cite{Montenegro2025, Zanardi2008, Rams2018}. Collapse and revival in the Jaynes-Cummings model belong to this family \cite{Eberly1980, Wineland1996, Brune1996, Raimond2001, Gea1990}, as does criticality-enhanced sensing in the quantum Rabi and Dicke models \cite{Kockum2019, FornDiaz2019, Garbe2020, Ilias2022, Lv2026}.

The present work belongs to the second family. The clock is the beat period of two discrete Rabi frequencies that live inside a purely two-qubit Hamiltonian. The physical mechanism is the same critical slowing down that critical sensors exploit: as a degeneracy between the two Rabi frequencies is approached, the internal clock slows down and the sensitivity to the control parameter diverges. The observable is the revival time of a two-frequency beat on a single-qubit inversion.

The entire analysis is analytic: the four-dimensional Hamiltonian is solved exactly in the even and odd subspaces, and every subsequent quantity (inversion, envelope, beat period, quantum Fisher information, classical Fisher information, and concurrence) is a closed-form expression. Numerical values and figures are direct evaluations of these formulas.

The model is the anisotropic interaction
\begin{equation}
H^{xy}=\frac12\hbar\omega(\sigma_{1z}+\sigma_{2z})+\hbar g\,\sigma_{1x}\sigma_{2y}
\label{eq:H}
\end{equation}
analyzed in detail by Omolo \textit{et al.}~\cite{Omolo2025}. The coupling $\sigma_{1x}\sigma_{2y}$ decomposes into a co-rotating, excitation-preserving (red-sideband) process and a counter-rotating, excitation-non-preserving (blue-sideband) process. At atomic resonance the red process is degenerate; the blue process is not, and it carries the sum frequency $2\omega$. The dimensionless ratio
\begin{equation}
f=\frac{\omega}{g}
\label{eq:f}
\end{equation}
therefore survives as a residual detuning even after the laboratory has set the two qubits on resonance. In the language of cavity QED, $f$ is the inverse of the usual ultrastrong-coupling parameter $\eta=g/\omega$ \cite{Niemczyk2010, Yoshihara2017, Kockum2019, FornDiaz2019}. Since $\omega>0$ and $g>0$, the residual detuning lies in $(0,\infty)$. All limiting statements that refer to the pole of $\tau_p$ or to the $f\to0$ behaviour of $F_Q$ are understood in the sense $f\to0^+$.

The residual detuning of Eq.~\eqref{eq:H} is algebraic. It is the sum-frequency detuning of the parity-violating blue piece of the coupling, and it cannot be removed by any tuning of the difference-frequency detuning. This is a statement about the conserved parity of the coupling and is equivalent to the statement, made in the series of companion papers \cite{Omolo2017a, Omolo2022a, Omolo2022b}, that the red and blue sidebands of a two-qubit coupling carry their own conserved excitation numbers and that the full coupling is their symmetrized sum. The parity structure is made explicit in Sec.~\ref{sec:parity}.

\subsection*{What is inherited and what is new}
The Hamiltonian~\eqref{eq:H}, the exact amplitudes $\mu_b,\nu_b,\mu_r,\nu_r$, the single-qubit inversion formula, the beat period $\tau_p=\pi/(\sqrt{1+f^2}-1)$, and the strong/intermediate/weak classification in $f$ were established in Ref.~\cite{Omolo2025}. That paper also noted that the beat is applicable in spectroscopy. The red/blue duality-symmetry framework, in which the red and blue sidebands are conjugates with their own conserved excitation numbers and the full Hamiltonian is their symmetrized sum, is likewise from Ref.~\cite{Omolo2025} and the companion papers \cite{Omolo2017a, Omolo2022a}.

The contribution of the present paper is the estimation-theoretic structure of that clock: the logarithmic sensitivity identity $S_{\rm rel}=-(1+R_b^{-1})/f$, the pure-state quantum Fisher information $F_Q(f,\tau)$ for the equatorial product state, the single-delay classical Fisher information $F_C(f,\tau)$, the trace-based classical Fisher information $F_C^{\rm tr}$, the pure- and mixed-state concurrence, the cross-Kerr shift analysis $f\to f+\varepsilon/2$, the Ramsey and swap-spectroscopy comparison, and a revival-constrained Fisher-based selection of the working point. A node-location protocol infers $\tau_p$ from a sampled trace; the operational figure of merit is therefore the trace-based classical Fisher information $F_C^{\rm tr}$.

\subsection*{Outline}
Section~\ref{sec:model} states the Hamiltonian and recalls the exact inversion and beat period. Section~\ref{sec:parity} derives the parity structure and the residual detuning. Section~\ref{sec:sensitivity} computes the first and second derivatives of $\tau_p$. Section~\ref{sec:fisher} derives the pure-state quantum Fisher information, the single-delay classical Fisher information, the trace-based classical Fisher information, the $f\to0^+$ limit, and the pure- and mixed-state concurrence. Section~\ref{sec:sensing} describes the laboratory protocol and introduces the visibility-weighted signal-to-noise ratio heuristic $\mathcal{V}(f)$. Section~\ref{sec:results} presents the revival-constrained QFI-optimal working point $f_{\rm opt,QFI}=\sqrt{4\pi/T_2}$, the trace-based Fisher information, and the hardware-facing window $f\approx0.5$--$0.8$, and benchmarks against standard coupler calibration. Section~\ref{sec:discussion} compares the scheme with Ramsey and swap spectroscopy. Section~\ref{sec:conclusion} collects the results. Appendices~\ref{app:beat}--\ref{app:gvar} record the algebra and the fixed-$\omega$ convention.

Throughout, we use scaled units $\tau=gt$ and dimensionless coherence time $T_2=gT_2^{\rm phys}$. We assume $\omega$ is varied at fixed $g$, so that $T_2=gT_2^{\rm phys}$ is fixed when $f$ varies. This is the convention under which the dimensionless coherence budget is the same at every $f$. The opposite convention, $g$ varied at fixed $\omega$, makes $T_2=gT_2^{\rm phys}$ itself a function of $f$. The revival-constrained extremum then moves upward in $f$; the shift is recorded in Appendix~\ref{app:gvar}. All numerical working points in the main text use fixed $g$.

\section{Model and exact dynamics}
\label{sec:model}
\subsection{Hamiltonian and the origin of residual detuning}
We consider two identical two-level systems with transition frequency $\omega$, coupled by Eq.~\eqref{eq:H}~\cite{Omolo2025}. Writing the Pauli operators in the atomic raising and lowering basis, $\sigma_{jx}=\sigma_{j+}+\sigma_{j-}$ and $\sigma_{jy}=-i(\sigma_{j+}-\sigma_{j-})$, the interaction expands exactly as
\begin{equation}
\begin{aligned}
\hbar g\,\sigma_{1x}\sigma_{2y}
&=i\hbar g(\sigma_{1+}\sigma_{2-}-\sigma_{1-}\sigma_{2+})\\
&\quad -i\hbar g(\sigma_{1+}\sigma_{2+}-\sigma_{1-}\sigma_{2-}).
\end{aligned}
\label{eq:split}
\end{equation}
The first term changes the joint excitation number by zero and is co-rotating (red sideband). The second changes it by $\pm2$ and is counter-rotating (blue sideband). At atomic resonance the co-rotating detuning vanishes; the counter-rotating piece still carries the sum frequency $2\omega$. The residual detuning is structural; the parity analysis of Sec.~\ref{sec:parity} makes the origin precise.

The isotropic exchange
$H^{XY}=\frac12\hbar\omega(\sigma_{1z}+\sigma_{2z})+\hbar g(\sigma_{1x}\sigma_{2x}+\sigma_{1y}\sigma_{2y})$
is purely co-rotating:
$\sigma_{1x}\sigma_{2x}+\sigma_{1y}\sigma_{2y}=2(\sigma_{1+}\sigma_{2-}+\sigma_{1-}\sigma_{2+})$.
It mixes neither $|ee\rangle$ with $|gg\rangle$ nor generates a blue carrier, and therefore possesses no period $\tau_p(f)$. A single bilinear $\sigma_{1x}\sigma_{2x}$ does contain a blue sideband and is locally equivalent to $\sigma_{1x}\sigma_{2y}$ under $U=\exp(-i\pi\sigma_{2z}/4)$, so the $XX$ and $\sigma_x\sigma_y$ couplings share the same $\tau_p(f)$. The quantitative formulae of this paper apply to any coupling that retains a counter-rotating piece; the isotropic $XY$ exchange is excluded by that criterion.

The even subspace $\mathrm{span}\{|ee\rangle,|gg\rangle\}$ and the odd subspace $\mathrm{span}\{|eg\rangle,|ge\rangle\}$ are invariant. In the odd subspace the free detuning vanishes at resonance and the coupling matrix element has magnitude $g$, so the Rabi frequency is $g$. In the even subspace the free splitting is $2\hbar\omega$ and the matrix element $\langle ee|\sigma_{1x}\sigma_{2y}|gg\rangle=-i$ produces the generalized Rabi frequency $2g\sqrt{1+f^2}$. In dimensionless units the only parameter left is $f=\omega/g$. The blue-sideband Rabi frequency is
\begin{equation}
R_b=\sqrt{1+f^2},
\label{eq:Rb}
\end{equation}
while the red-sideband Rabi frequency is $R_r=1$. The regime classification established in Ref.~\cite{Omolo2025} is: $0<f<1$ strong-coupling window, clean periodic beat; $f=1$ intermediate coupling, beat breaks down; $f>1$ weak coupling, blue-sideband oscillation dies out. We use this classification throughout.
\subsection{Parity structure and the residual detuning}
\label{sec:parity}
Define the joint excitation number
\begin{equation}
\mathcal{N}
=\tfrac12(\sigma_{1z}+\sigma_{2z})+1,
\label{eq:N}
\end{equation}
which counts the number of qubits in $|e\rangle$: it takes the values $0,1,1,2$ on the ordered basis $\{|gg\rangle,|ge\rangle,|eg\rangle,|ee\rangle\}$. The corresponding parity operator is
\begin{equation}
\Pi=e^{i\pi\mathcal{N}},
\label{eq:Pi}
\end{equation}
with eigenvalues $\Pi=+1$ on the odd-parity sector $\{|ge\rangle,|eg\rangle\}$ and $\Pi=-1$ on the even-parity sector $\{|gg\rangle,|ee\rangle\}$. The operator $\Pi$ commutes with the free Hamiltonian $\frac12\hbar\omega(\sigma_{1z}+\sigma_{2z})$ by construction, and it commutes with the interaction term $\hbar g\,\sigma_{1x}\sigma_{2y}$ because the coupling is bilinear in the two qubits and therefore preserves the number of excitations modulo two.

The two pieces of Eq.~\eqref{eq:split} have opposite parity. The co-rotating (red) piece $i\hbar g(\sigma_{1+}\sigma_{2-}-\sigma_{1-}\sigma_{2+})$ preserves $\Pi$: it moves one excitation between the two qubits without changing the total. The counter-rotating (blue) piece $-i\hbar g(\sigma_{1+}\sigma_{2+}-\sigma_{1-}\sigma_{2-})$ violates $\Pi$: it moves the state between $|gg\rangle$ and $|ee\rangle$, and between $|eg\rangle$ and $|ge\rangle$, always by two units of $\mathcal{N}$. Consequently the Hamiltonian splits into two invariant parity sectors, and the even sector carries the full $f$-dependence through the blue matrix element.

The residual detuning is a consequence of this structure. The free Hamiltonian in the even sector is $\hbar\omega(\sigma_{1z}+\sigma_{2z})/2$, whose diagonal entries are $\pm\hbar\omega$ on $|gg\rangle$ and $|ee\rangle$. Adding the coupling produces the generalized Rabi frequency $2\hbar g\sqrt{1+f^2}$. The ratio $f$ is the ratio of the $2\omega$ sum-frequency splitting to the coupling $g$, and it is the only parameter left in the even-sector dynamics. The blue sideband is the parity-violating piece of a parity-preserving coupling and is therefore unaffected by any tuning of the difference frequency; the same structure appears in the atom-field Rabi model, where the residual blue-sideband detuning is the sum frequency $\omega_0+\omega$ and is conserved by the counter-rotating vertex \cite{Omolo2017a, Omolo2022a}. The two-qubit beat is the minimal setting in which this structure is analytically tractable.
\subsection{Initial state and exact amplitudes}
Both qubits are prepared in the equatorial superposition $|+\rangle_j=(|g_j\rangle+|e_j\rangle)/\sqrt{2}$, so the joint state is the product
\begin{equation}
|\psi(0)\rangle=|+\rangle_1|+\rangle_2.
\label{eq:psi0}
\end{equation}
The time-evolved state in scaled time $\tau=gt$ admits the exact expansion~\cite{Omolo2025}
\begin{equation}
|\psi(\tau)\rangle
=\mu_b|e_1e_2\rangle+\nu_b|g_1g_2\rangle
+\mu_r|e_1g_2\rangle+\nu_r|g_1e_2\rangle,
\label{eq:psi_t}
\end{equation}
with amplitudes
\begin{align}
\mu_b&=\frac12\cos(R_b\tau)-\frac{1}{2R_b}\sin(R_b\tau)
-i\frac{f}{2R_b}\sin(R_b\tau),
\label{eq:mub}\\
\nu_b&=\frac12\cos(R_b\tau)+\frac{1}{2R_b}\sin(R_b\tau)
+i\frac{f}{2R_b}\sin(R_b\tau),
\label{eq:nub}\\
\mu_r&=\frac12[\cos\tau+\sin\tau],
\label{eq:mur}\\
\nu_r&=\frac12[\cos\tau-\sin\tau].
\label{eq:nur}
\end{align}
The red amplitudes $(\mu_r,\nu_r)$ oscillate at frequency $1$ and do not depend on $f$. The blue amplitudes $(\mu_b,\nu_b)$ oscillate at $R_b$ and carry the entire $f$ dependence. The two subspaces evolve independently, which is the selection rule of Eq.~\eqref{eq:split} made precise by Eq.~\eqref{eq:Pi}.
\subsection{Single-qubit inversion}
The inversion of qubit 1 is $\sigma_{1z}(\tau)=\frac12(Z_+(\tau)+Z_-(\tau))$, with $Z_+(\tau)=-R_b^{-1}\sin(2R_b\tau)$ and $Z_-(\tau)=\sin(2\tau)$. Hence
\begin{equation}
\sigma_{1z}(\tau)
=\frac12\left[\sin(2\tau)-\frac{1}{R_b}\sin(2R_b\tau)\right].
\label{eq:sigma1z}
\end{equation}
This is the superposition of two harmonic carriers at frequencies $\Omega_r=2$ and $\Omega_b=2R_b$. For small $f$ the two amplitudes are almost equal and the cancellation at early times is almost complete.

The present beat comprises exactly two frequencies, the envelope is strictly periodic, and the period is a function of $f$ alone. It is distinct from the multi-frequency collapse and revival of the Jaynes-Cummings model \cite{Eberly1980,Narozhny1981}.
\subsection{Beat period}
\begin{figure*}[t]
\includegraphics[width=0.95\textwidth]{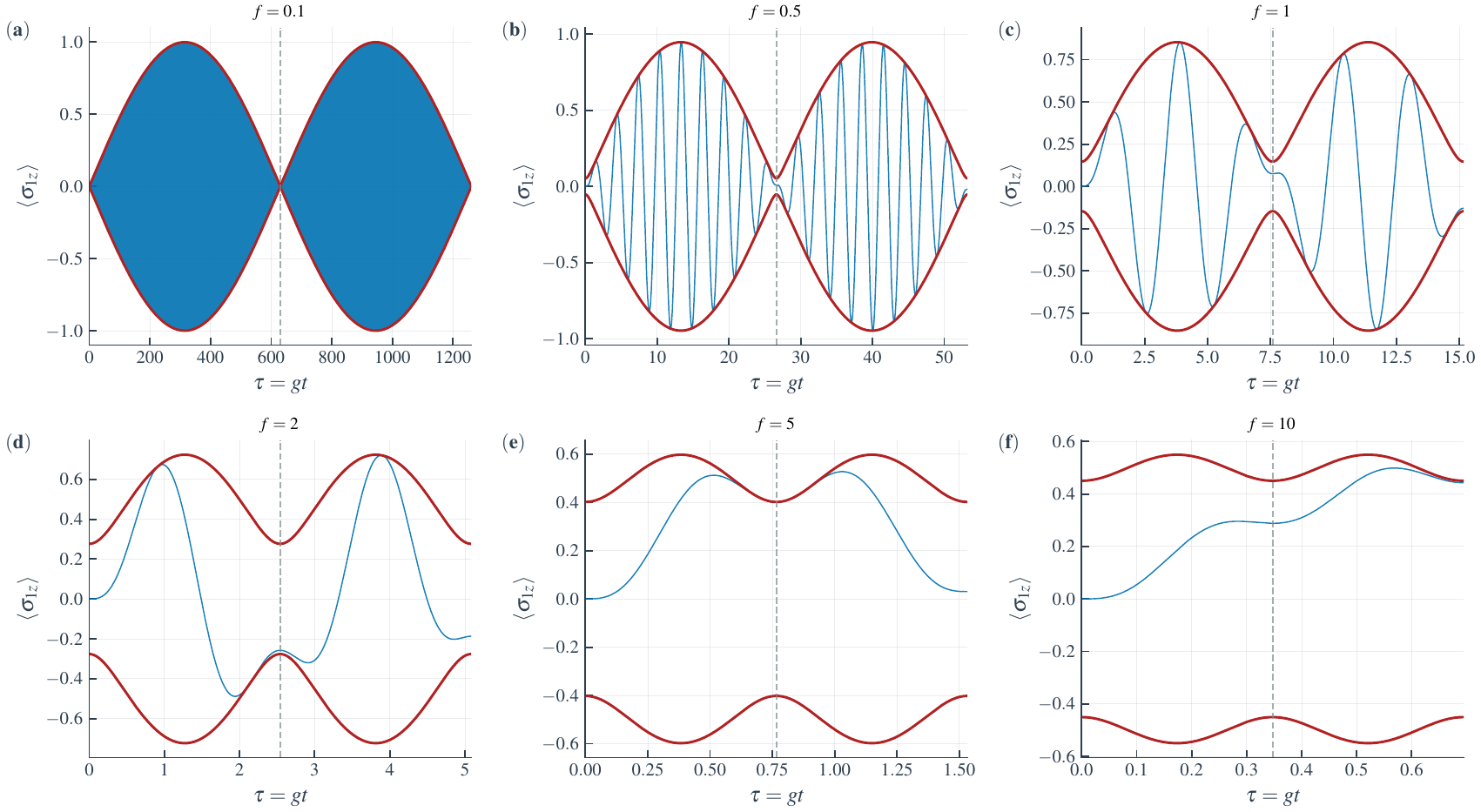}
\caption{Exact single-qubit inversion $\sigma_{1z}(\tau)$ (thin blue) at $f=0.1$, $0.5$, $1$, $2$, $5$, and $10$, with the analytic envelope $A(\tau)$ of Eq.~\eqref{eq:envelope} (crimson solid) and the first envelope node $\tau_p$ (vertical dashed). For small $f$ the envelope is a minimum at $\tau=0$ and at $\tau_p$, and a maximum at $\tau_p/2$. As $f$ increases the envelope modulation shrinks and the beat collapses toward a single Rabi oscillation; at $f=10$ the modulation $(A_{\max}-A_{\min})/A_{\max}$ is $18\%$.}
\label{fig:beat_curves}
\end{figure*}

Writing Eq.~\eqref{eq:sigma1z} as a sum of two sines of amplitudes $a=1/2$ and $b=1/(2R_b)$ gives the exact envelope
\begin{equation}
A(\tau)=\sqrt{a^2+b^2-2ab\cos[2(R_b-1)\tau]}.
\label{eq:envelope}
\end{equation}
At $\tau=0$ one has $A(0)=|a-b|=\frac12(1-R_b^{-1})\simeq f^2/4$ for $f\to0^+$. The envelope reaches its first maximum $a+b$ at $\tau_p/2$ and returns to the initial node when the accumulated phase difference is $2\pi$:
\begin{equation}
\tau_p(f)=\frac{2\pi}{\Omega_b-\Omega_r}
=\frac{\pi}{R_b-1}=\frac{\pi}{\sqrt{1+f^2}-1}.
\label{eq:taup}
\end{equation}
This is Eq.~(35) of Ref.~\cite{Omolo2025} and is the difference between the two Rabi frequencies $R_b$ and $R_r=1$ in units of $g$. Rationalizing the denominator gives $\tau_p(f)=\pi(\sqrt{1+f^2}+1)/f^2$, from which
\begin{align}
\tau_p(f)&\simeq\frac{2\pi}{f^2},\qquad f\ll1,
\label{eq:taup_small}\\
\tau_p(f)&\simeq\frac{\pi}{f},\qquad f\gg1.
\label{eq:taup_large}
\end{align}
Figure~\ref{fig:beat_curves} shows the exact inversion $\sigma_{1z}(\tau)$ at six representative values of $f$, together with the analytic envelope. For $f=0.1$ the carriers cancel at $\tau=0$, reach full contrast at $\tau_p/2\simeq315$, and cancel again at $\tau_p=629.9$. For $f=1$ the period is $\tau_p=7.584$. The envelope remains visible in Fig.~\ref{fig:beat_curves}, although the trace has left the small-$f$ two-carrier regime. For $f=5$ the period $\tau_p=0.766$ is comparable to a single carrier period. At $f=10$ the period $\tau_p=0.347$ likewise sits at the fast carrier period, the envelope modulation $(A_{\max}-A_{\min})/A_{\max}$ drops to $18\%$, and the trace appears as a fast oscillation with weak residual modulation.

\section{Sensitivity of the revival time}
\label{sec:sensitivity}
\subsection{First derivative and relative sensitivity}
\begin{figure}[t]
\includegraphics[width=0.95\columnwidth]{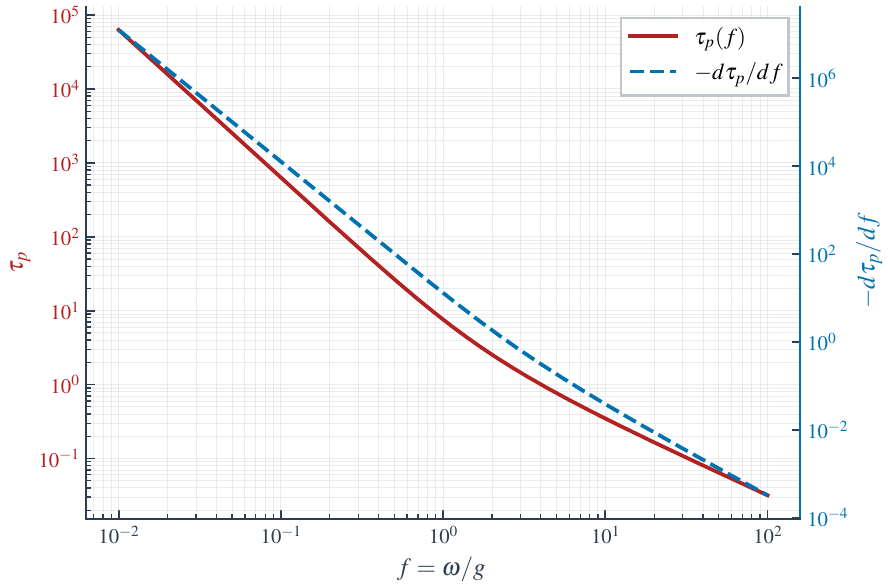}
\caption{Beat revival time $\tau_p(f)$ (crimson solid, left axis) and absolute sensitivity $-d\tau_p/df$ (blue dashed, right axis) versus residual detuning $f=\omega/g$ on logarithmic axes. Both curves fall monotonically. The ultrastrong window $f\ll1$ is the region of long interrogation and large derivative. At $f=0.01$ one has $\tau_p=6.283\times10^4$ and $|d\tau_p/df|=1.257\times10^7$.}
\label{fig:tau_and_deriv}
\end{figure}

\begin{figure}[t]
\includegraphics[width=0.95\columnwidth]{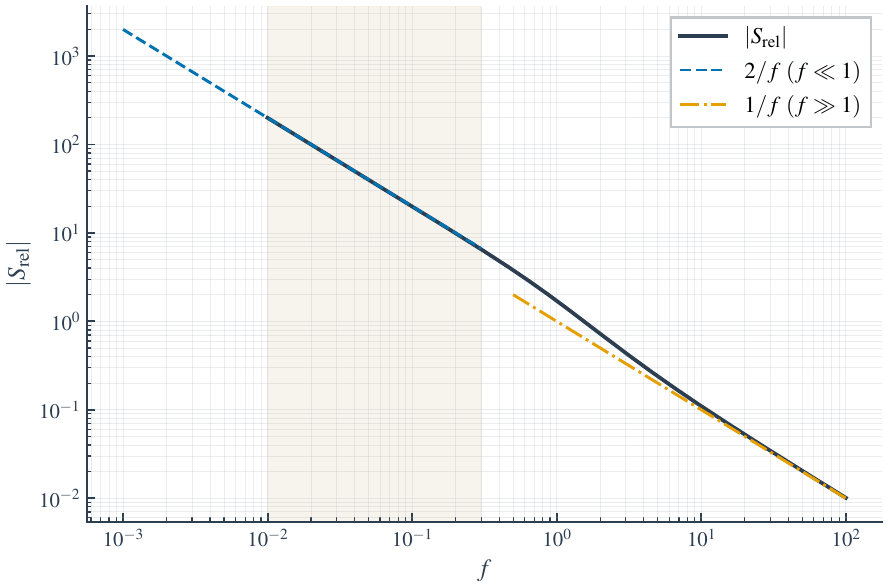}
\caption{Exact relative sensitivity $|S_{\rm rel}|$ (dark solid) versus $f$, with the limits $2/f$ (blue dashed) and $1/f$ (orange dash-dotted). The shaded interval $f\lesssim0.3$ is the window in which $S_{\rm rel}\simeq-2/f$ is used for the analytic working point. At $f=0.01$ the exact value is $|S_{\rm rel}|=199.995$, so the leading formula $-2/f$ is accurate to $0.0025\%$.}
\label{fig:rel_sensitivity}
\end{figure}

Differentiating Eq.~\eqref{eq:taup} with respect to $f$ yields
\begin{equation}
\frac{d\tau_p}{df}=-\frac{\pi f}{(R_b-1)^2R_b}.
\label{eq:dtau}
\end{equation}
The magnitude $|d\tau_p/df|$ diverges as $4\pi/f^3$ for $f\to0^+$ and falls as $\pi/f^2$ for $f\to\infty$. The logarithmic derivative is the identity
\begin{equation}
S_{\rm rel}(f)
\equiv\frac{1}{\tau_p}\frac{d\tau_p}{df}
=-\frac{1}{f}\left(1+\frac{1}{R_b}\right)
=-\frac{f}{R_b(R_b-1)},
\label{eq:Srel}
\end{equation}
with limits
\begin{align}
S_{\rm rel}(f)&\simeq-\frac{2}{f},\qquad f\ll1,
\label{eq:Srel_small}\\
S_{\rm rel}(f)&\simeq-\frac{1}{f},\qquad f\gg1.
\label{eq:Srel_large}
\end{align}
In the strong-coupling window
\begin{equation}
|f\,S_{\rm rel}(f)|=1+\frac{1}{R_b}\simeq2,
\label{eq:fS}
\end{equation}
so a fractional uncertainty in the measured revival converts into a fractional uncertainty in $f$ with a universal factor of one half,
\begin{equation}
\frac{\delta f}{f}
=\frac{\delta\tau_p}{\tau_p}\frac{1}{|f\,S_{\rm rel}|}
\simeq\frac12\frac{\delta\tau_p}{\tau_p},\qquad f\ll1.
\label{eq:precision}
\end{equation}
The companion statement for the absolute uncertainty is
\begin{equation}
\delta f=\frac{\delta\tau_p}{|d\tau_p/df|}
=\frac{\delta\tau_p/\tau_p}{|S_{\rm rel}|}.
\label{eq:absprec}
\end{equation}
Equations~\eqref{eq:precision} and~\eqref{eq:absprec} relate fractional and absolute uncertainties, respectively.
Figures~\ref{fig:tau_and_deriv} and~\ref{fig:rel_sensitivity} show the landscape over four decades of $f$. Both $\tau_p(f)$ and $|d\tau_p/df|$ fall monotonically, and the exact $|S_{\rm rel}|$ is indistinguishable from $2/f$ for $f\lesssim0.3$. At $f=0.01$ the exact value is $|S_{\rm rel}|=199.995$, while the leading formula gives $2/f=200$. The relative difference is $0.0025\%$.
\subsection{Curvature}
\begin{figure}[t]
\includegraphics[width=0.95\columnwidth]{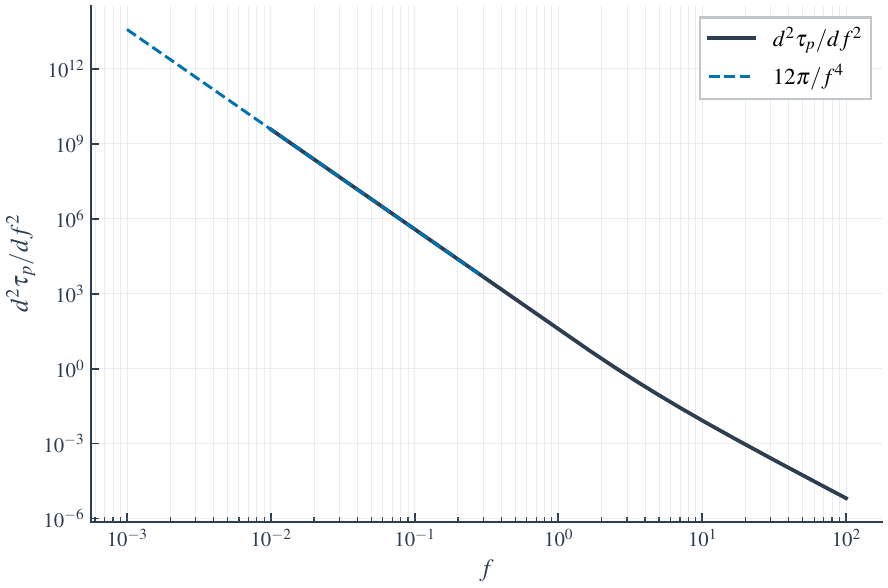}
\caption{Exact curvature $d^2\tau_p/df^2$ (dark solid) and the small-$f$ law $12\pi/f^4$ (blue dashed). Agreement holds through $f\lesssim0.3$, which is the same window in which $S_{\rm rel}\simeq-2/f$. The curvature is $3.8\times10^9$ at $f=0.01$.}
\label{fig:curvature}
\end{figure}

A second differentiation of Eq.~\eqref{eq:taup} produces
\begin{equation}
\frac{d^2\tau_p}{df^2}
=\frac{\pi(2f^4+f^2+R_b-1)}{(1+f^2)^2(R_b-1)^3}.
\label{eq:d2tau}
\end{equation}
For $f\ll1$ this reduces to $12\pi/f^4$, exactly the derivative of the leading term $-4\pi/f^3$ of $d\tau_p/df$. A linear error-propagation formula that ignores Eq.~\eqref{eq:d2tau} underestimates the systematic shift of $\tau_p$ whenever the trial value of $f$ is not already close to the true value. Figure~\ref{fig:curvature} shows the exact curvature against the small-$f$ law. Agreement holds through $f\lesssim0.3$; the second derivative is $3.8\times10^9$ at $f=0.01$.
\subsection{Critical slowing down at the degeneracy}
The small-$f$ divergence of $S_{\rm rel}$ is critical slowing down at a degeneracy. In the limit $f\to0^+$ the red and blue Rabi frequencies coincide, the beat frequency vanishes, and there is no revival at any finite time. An infinitesimal $f$ opens a gap $R_b-1\simeq f^2/2$ in that degeneracy, and the revival time drops from infinity as $1/f^2$. Logarithmic differentiation of a $1/f^2$ pole produces a $2/f$ divergence.
This is the same mechanism that critical quantum sensors exploit \cite{Zanardi2008, Garbe2020, Ilias2022}. Those sensors use a many-body gap closing at a finite-component quantum phase transition; the present clock uses a two-qubit degeneracy at $f\to0^+$. Both are spectral degeneracies that produce divergent susceptibilities and that require the laboratory to prepare the system near the degeneracy and to wait for the internal clock to tick. The same slowing-down mechanism appears in the period of a weakly detuned Foucault pendulum and the beat of two almost equal audio tones.
A clock that ticks slowly spends a long time exposed to noise. Section~\ref{sec:sensing} converts that trade-off into a figure of merit.

\section{Quantum and classical Fisher information}
\label{sec:fisher}
The derivatives of Sec.~\ref{sec:sensitivity} convert a timing error into a parameter error. They do not say how small that timing error can be. The quantum Cram\'er--Rao bound supplies the missing statement. For a pure state the quantum Fisher information with respect to $f$ is
\begin{equation}
F_Q=4\left(\langle\partial_f\psi|\partial_f\psi\rangle
-|\langle\psi|\partial_f\psi\rangle|^2\right)
\label{eq:FQ_def}
\end{equation}
\cite{Braunstein1994,Paris2009}. The red amplitudes do not depend on $f$. All sensitivity sits in $\mu_b$ and $\nu_b$. Substituting into Eq.~\eqref{eq:FQ_def} produces the closed form derived in Appendix~\ref{app:FQ},
\begin{equation}
F_Q(f,\tau)
=\frac{2f^2R_b^2\tau^2+2\sin^2(R_b\tau)-\sin^4(R_b\tau)}{R_b^4}.
\label{eq:FQ}
\end{equation}
\subsection{The correct \texorpdfstring{$f\to0^+$}{f to 0+} limit}
The exact limit of Eq.~\eqref{eq:FQ} as $f\to0^+$ at fixed $\tau$ is
\begin{equation}
\lim_{f\to0^+}F_Q(f,\tau)=\sin^2\tau\,(2-\sin^2\tau),
\label{eq:FQ_fzero}
\end{equation}
which is $\mathcal{O}(1)$ for all $\tau$. The quadratic form
\begin{equation}
F_Q(f,\tau)\simeq\frac{2f^2}{1+f^2}\tau^2=\frac{2f^2}{R_b^2}\tau^2
\label{eq:FQ_lead}
\end{equation}
is the asymptotic of Eq.~\eqref{eq:FQ} in the regime $f\tau\gg1$, where the $\tau^2$ term in the numerator dominates the bounded trigonometric remainder. The $f\to0^+$ limit at fixed $\tau$ is the $\mathcal{O}(1)$ floor of Eq.~\eqref{eq:FQ_fzero}. The crossover between the two regimes is at $f\tau\sim1$.

Two contributions must be separated. The phase-like contribution comes from $R_b\tau=\sqrt{1+f^2}\,\tau$, which vanishes as $f\to0$ when $\tau$ is fixed. The amplitude-like contribution comes from the explicit $f$ dependence of the coefficients $\pm f/(2R_b)$ in Eqs.~\eqref{eq:mub}--\eqref{eq:nub}, which is $\mathcal{O}(1)$ at $f\to0$. The floor $\sin^2\tau(2-\sin^2\tau)$ survives because the amplitude contribution remains. The $1/f$ hypersensitivity of the revival estimator arises from the requirement to wait $\tau_p\simeq2\pi/f^2$, not from an enhancement already present in the state at fixed time.
\subsection{Revival interrogation}
\begin{figure}[t]
\includegraphics[width=0.95\columnwidth]{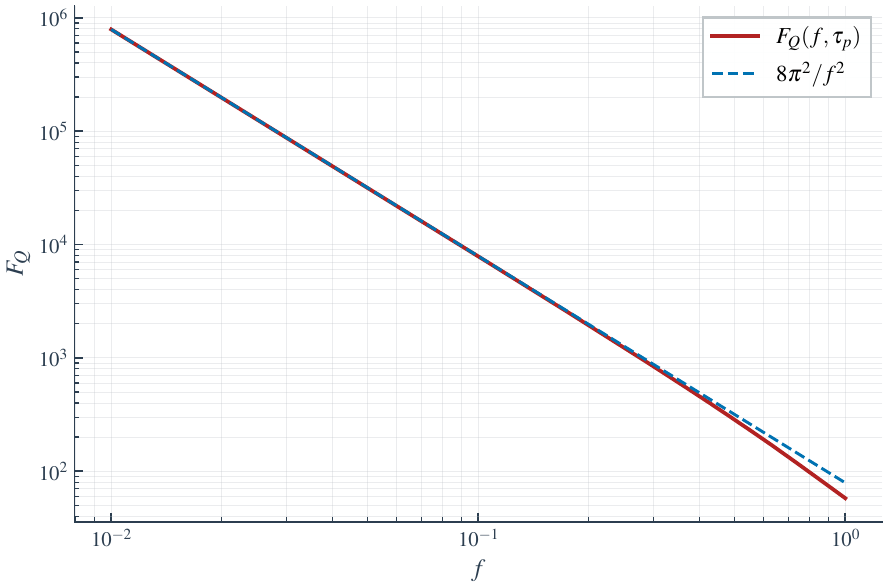}
\caption{Pure-state quantum Fisher information $F_Q(f,\tau_p)$ evaluated at the revival (crimson solid) and the small-$f$ law $8\pi^2/f^2$ (blue dashed). The two curves remain indistinguishable through the ultrastrong window. The $1/f^2$ growth is obtained by waiting $\tau_p\simeq2\pi/f^2$.}
\label{fig:FQ_taup}
\end{figure}

The revival estimator waits $\tau=\tau_p(f)\simeq2\pi/f^2$. Substitution of that time into Eq.~\eqref{eq:FQ_lead} gives
\begin{equation}
F_Q(f,\tau_p(f))\simeq\frac{8\pi^2}{f^2},\qquad f\ll1.
\label{eq:FQ_taup}
\end{equation}
Figure~\ref{fig:FQ_taup} compares the exact $F_Q(f,\tau_p)$ with this leading law. At $f=0.01$ one has $F_Q(\tau_p)=7.895\times10^5$ against $8\pi^2/f^2=7.896\times10^5$, a relative agreement of $5\times10^{-5}$. A single shot then obeys
\begin{equation}
\delta f\ge\frac{1}{\sqrt{F_Q(\tau_p)}}\simeq\frac{f}{2\sqrt{2}\,\pi}.
\label{eq:CR_taup}
\end{equation}
After $N$ independent revival shots the relative bound is independent of $f$,
\begin{equation}
\frac{\delta f}{f}\ge\frac{1}{2\sqrt{2}\,\pi\sqrt{N}}
\simeq\frac{0.113}{\sqrt{N}}.
\label{eq:relCR}
\end{equation}
If $\omega$ is known spectroscopically and $g=\omega/f$ is the unknown, the same number is the Cram\'er--Rao bound on $\delta g/g$. Equation~\eqref{eq:relCR} is the precise content of the factor one half in Eq.~\eqref{eq:precision}.
\subsection{Trace-based classical Fisher information}
\label{sec:trace}
A laboratory measurement is a set of $n$ delays $\tau_i$ on an interval, each measured with $M$ projective shots. With a phenomenological contrast $e^{-\tau/T_2}$ (see Sec.~\ref{sec:dephasing} for the channel convention), the inversion is $m_i=\sigma_{1z}(\tau_i)e^{-\tau_i/T_2}$ and the classical Fisher information of the whole trace with respect to $f$ is
\begin{equation}
F_C^{\rm tr}(f)
=M\sum_{i=1}^{n}
\frac{[\partial_f m_i]^2}{1-m_i^2}.
\label{eq:FCtr}
\end{equation}
Equation~\eqref{eq:FCtr} is the Cram\'er--Rao content of a parametric fit of Eq.~\eqref{eq:sigma1z} under projection noise. The likelihood is a product of independent Bernoulli factors at each delay, with inversion $m_i$ and variance $1-m_i^2$. It is the operational figure of merit of a sampled inversion. We evaluate it at the revival-constrained stationary point of the phenomenological damped QFI and at the neighboring values of $f$ in Table~\ref{tab:working_points}. The working point itself is selected by the revival-constrained damped QFI; $F_C^{\rm tr}$ is then computed at that point. A $\tau_p(f)$-tied grid makes any maximisation of $F_C^{\rm tr}$ over $f$ protocol-dependent.

Two modeling choices are stated explicitly. First, the sampling grid $\{\tau_i\}$ is uniform on $[0,\tau_p(f)]$, so its density in absolute time depends on $f$. A fixed absolute grid, or a fixed total shot budget $\sum_i M_i$, would give different results. Second, the envelope $e^{-\tau/T_2}$ is treated as $f$-independent, corresponding to varying $\omega$ at fixed $g$ (so that $T_2=gT_2^{\rm phys}$ is fixed). The opposite convention, fixed $\omega$ and varying $g$, adds a term $\partial_f T_2$ to $\partial_f m_i$ and changes the quantitative optimum. We use the fixed-$g$ convention throughout.

A single $\sigma_{1z}$ measurement at delay $\tau$ has classical Fisher information
\begin{equation}
F_C(f,\tau)=\frac{[\partial_f\sigma_{1z}(\tau)]^2}{1-[\sigma_{1z}(\tau)]^2},
\label{eq:FC}
\end{equation}
with
\begin{equation}
\partial_f\sigma_{1z}
=-\frac{f\tau}{R_b^2}\cos(2R_b\tau)
+\frac{f}{2R_b^3}\sin(2R_b\tau)
\label{eq:dsz}
\end{equation}
from Eq.~\eqref{eq:sigma1z}. At the envelope node $\tau=\tau_p$ the carrier phase $2\tau_p$ is not fixed, and $\sigma_{1z}(\tau_p)=\frac12\sin(2\tau_p)(1-R_b^{-1})$. Consequently $F_C(\tau_p)$ varies from near zero to $\mathcal{O}(F_Q)$ with that phase. The quantity to estimate is the node location itself, or the pair of carrier frequencies in a fit of the whole trace.
\subsection{Dephasing channel and the damped quantum Fisher information}
\label{sec:dephasing}
The $e^{-\tau/T_2}$ envelope used throughout is a phenomenological contrast model. Pure $\sigma_z$ dephasing multiplies off-diagonal density-matrix elements by $e^{-t/T_2}$, which for a $\sigma_z$-diagonal observable such as $\langle\sigma_{1z}\rangle$ leaves the populations unchanged. The envelope applied here models a combined amplitude-damping-and-dephasing channel with a single effective $T_2$, or equivalently a $\sigma_z$ dephasing channel combined with a readout-axis rotation. The standard phenomenological form
\begin{equation}
F_Q^{\rm d}(f,\tau)=F_Q(f,\tau)e^{-2\tau/T_2}
\end{equation}
is used. We call this the damped quantum Fisher information. Changing the exponent to $e^{-4\tau/T_2}$ moves $\tau_\ast$ and rescales the numbers in Table~\ref{tab:ramsey_compare}; the ordering of the two protocols is unchanged.

\begin{figure}[t]
\includegraphics[width=0.95\columnwidth]{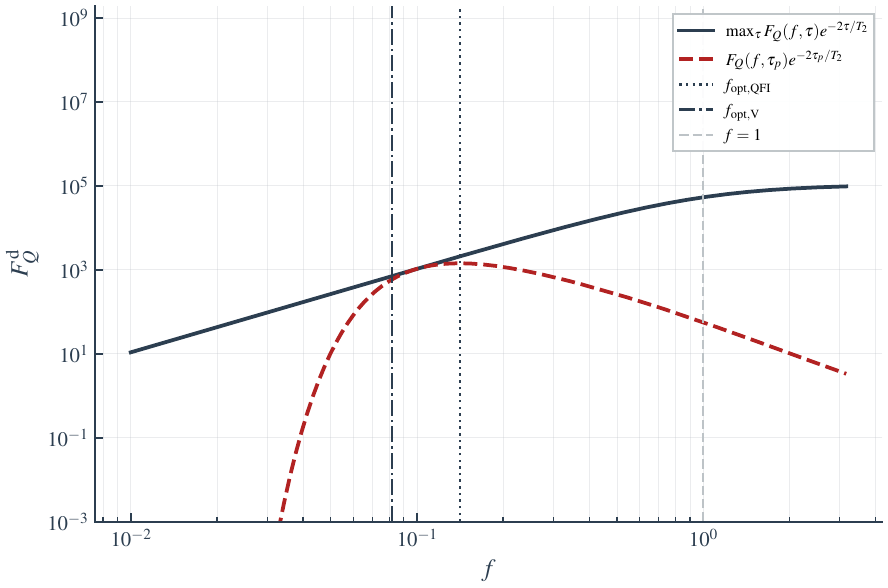}
\caption{Damped quantum Fisher information. Solid: $\max_\tau F_Q(f,\tau)e^{-2\tau/T_2}$. Dashed (crimson): $F_Q(f,\tau_p)e^{-2\tau_p/T_2}$, the damped QFI evaluated at the revival. The dotted vertical line is the revival-constrained QFI-optimal point $f_{\rm opt,QFI}=\sqrt{4\pi/T_2}$; the dash-dotted vertical line is the maximizer of the visibility-weighted heuristic $f_{\rm opt,\mathcal{V}}=2\sqrt{\pi/(3T_2)}$; the dashed-gray vertical line is $f=1$. The QFI-optimal point sits between the heuristic maximizer and the frequency-dominated benchmark. The maximum-over-$\tau$ curve saturates at large $f$ because $F_Q\to2\tau^2$ and $\tau=T_2$ is fixed, whereas the revival curve continues to decay.}
\label{fig:damped_qfi}
\end{figure}

Figure~\ref{fig:damped_qfi} shows the damped QFI as a function of $f$ at $T_2=628.32$. The solid curve is $\max_\tau F_Q(f,\tau)e^{-2\tau/T_2}$; the dashed curve is the same quantity evaluated at the revival. The two curves separate at $f\gtrsim0.05$: the maximum-over-$\tau$ curve grows toward its saturation value $2T_2^2e^{-2}$, while the revival curve peaks near $f_{\rm opt,QFI}$ and decays on both sides.

The $T_2$ convention is: $\omega$ is varied at fixed $g$, so that $T_2=gT_2^{\rm phys}$ is fixed when $f$ varies. This is the convention used throughout. If instead $g$ were varied at fixed $\omega$, then $T_2=gT_2^{\rm phys}$ itself would vary with $f$, the derivative $\partial_f m_i$ would acquire an additional term $\partial_f T_2$, and the working point would shift. If both $g$ and $\omega$ vary, the same additional term appears. The present paper treats only the fixed-$g$, varying-$\omega$ case.
\subsection{Entanglement of the joint state}
\label{sec:entanglement}
The joint state Eq.~\eqref{eq:psi_t} is generically entangled, and the entanglement is generated by the same blue-sideband term that carries the residual detuning. Because the clock is built from a two-qubit interaction, the entanglement is part of the state and its dynamics is locked to the same revival timescale as the inversion. This section characterizes that dynamics in the pure-state limit and under the phenomenological dephasing used throughout the paper. The concurrence supplies an independent diagnostic of the clock.
\subsubsection{Pure-state concurrence}
For a pure two-qubit state of the form Eq.~\eqref{eq:psi_t}, the Wootters concurrence is \cite{Wootters1998, Omolo2022b}
\begin{equation}
\mathcal{C}_{\rm pure}(\tau)
=2\left|\mu_b\nu_b-\mu_r\nu_r\right|.
\label{eq:concurrence}
\end{equation}
The two products reduce to
\begin{equation}
\mu_r\nu_r=\tfrac14\cos(2\tau),
\label{eq:product_r}
\end{equation}
and
\begin{equation}
\begin{aligned}
\mu_b\nu_b
&=\tfrac14\cos^2(R_b\tau)
-\frac{1-f^2}{4R_b^2}\sin^2(R_b\tau) \\
&\quad -i\,\frac{f}{2R_b^2}\sin^2(R_b\tau).
\end{aligned}
\label{eq:product_b}
\end{equation}
The concurrence is therefore a closed-form function of $f$ and $\tau$. Equation~\eqref{eq:product_b} shows explicitly that at $f\to0$ the two products cancel, $\mu_b\nu_b=\mu_r\nu_r=\cos(2\tau)/4$, so $\mathcal{C}_{\rm pure}(\tau)=0$ for all $\tau$: when the two Rabi frequencies coincide, the joint state is a product at every time. For any $f>0$ the two products differ and the state is entangled.

The entanglement revives on the same $\tau_p$ timescale as the single-qubit inversion, because it is built from the same pair of carriers. Its extrema and nodes coincide with those of the envelope $A(\tau)$. At the QFI-optimal working point, the pure-state concurrence at the revival is
\begin{equation}
\mathcal{C}_{\rm pure}(\tau_p)=0.1400,
\label{eq:Cpure_tp}
\end{equation}
in agreement with the small-$f$ law $\mathcal{C}_{\rm pure}(\tau_p)=f/R_b=0.1400$ to $6\times10^{-5}$ relative error. A measurement of the concurrence by two-qubit state tomography at a set of delays provides a second estimator of $\tau_p$ and therefore of $f$, independent of the single-qubit inversion. The corresponding pure-state Fisher information is
\begin{equation}
F_C^{\rm conc}(f,\tau)
=\frac{[\partial_f\mathcal{C}_{\rm pure}(\tau)]^2}
       {1-\mathcal{C}_{\rm pure}(\tau)^2},
\label{eq:FCconc}
\end{equation}
which may be compared with the single-qubit $F_C(f,\tau)$ of Eq.~\eqref{eq:FC}.
\subsubsection{Mixed-state concurrence under the dephasing channel}
\label{sec:mixed_conc}
The pure-state concurrence Eq.~\eqref{eq:concurrence} is exact when the state is pure. Under the phenomenological contrast $e^{-\tau/T_2}$, the state becomes mixed and the Wootters concurrence acquires the general mixed-state form. To make the computation explicit we adopt one channel and state it.

We model the dephasing as independent depolarizing channels on the two qubits with parameter
\begin{equation}
p(\tau)=1-q,\qquad q=e^{-\tau/T_2}.
\label{eq:depol_p}
\end{equation}
The single-qubit channel is $\mathcal{D}_p[\rho]=(1-p)\rho+p\,\mathrm{Tr}[\rho]\,I/2$, which damps every component of the single-qubit Bloch vector by the factor $q$ and therefore damps $\langle\sigma_{1z}\rangle$ by exactly $q=e^{-\tau/T_2}$. This is the same contrast that appears in the inversion Eq.~\eqref{eq:sigma1z} of the main text and defines the model consistently.

Applying the channel independently on each qubit to the pure state $\rho_0(\tau)=|\psi(\tau)\rangle\langle\psi(\tau)|$ gives
\begin{equation}
\rho(\tau)=q^2\rho_0
+pq\!\left(\rho_0^{(1)}\!\otimes\!\tfrac{I_2}{2}
+\tfrac{I_1}{2}\!\otimes\!\rho_0^{(2)}\right)
+p^2\tfrac{I}{4},
\label{eq:rho_mixed}
\end{equation}
where $\rho_0^{(i)}=\mathrm{Tr}_i[\rho_0]$ are the single-qubit reduced states of the un-dephased joint state. In matrix form, on the ordered basis $\{|ee\rangle,|eg\rangle,|ge\rangle,|gg\rangle\}$, this is
\begin{equation}
\rho(\tau)\!=\!
\begin{pmatrix}
|\mu_b|^2 & \mu_b\mu_r^* q & \mu_b\nu_r^* q & \mu_b\nu_b^* q^2 \\
\mu_r\mu_b^* q & |\mu_r|^2 & \mu_r\nu_r^* q^2 & \mu_r\nu_b^* q \\
\nu_r\mu_b^* q & \nu_r\mu_r^* q^2 & |\nu_r|^2 & \nu_r\nu_b^* q \\
\nu_b\mu_b^* q^2 & \nu_b\mu_r^* q & \nu_b\nu_r^* q & |\nu_b|^2
\end{pmatrix}\!.
\label{eq:rho_matrix}
\end{equation}
Each coherence decays by one factor of $q$ per qubit on which the two basis states differ, and the diagonal entries are unchanged because depolarizing preserves the populations. At $q=1$ the matrix reduces to the pure state $|\psi(\tau)\rangle\langle\psi(\tau)|$.

The concurrence of Eq.~\eqref{eq:rho_matrix} is given by the Wootters formula for a general two-qubit mixed state \cite{Wootters1998}
\begin{equation}
\mathcal{C}(\rho)=\max\!\left(0,\lambda_1-\lambda_2-\lambda_3-\lambda_4\right),
\label{eq:wootters}
\end{equation}
where $\lambda_i=\sqrt{\mathrm{eig}_i(\rho\tilde\rho)}$ are the non-negative square roots of the eigenvalues of $\rho\tilde\rho$ in decreasing order, and
\begin{equation}
\tilde\rho=(\sigma_y\otimes\sigma_y)\rho^*(\sigma_y\otimes\sigma_y).
\label{eq:tilde_rho}
\end{equation}
For the density matrix Eq.~\eqref{eq:rho_matrix}, the entries of $\tilde\rho$ are obtained by the same channel with the amplitudes cyclically permuted according to $(\mu_b,\mu_r,\nu_r,\nu_b)\to(\nu_b^*,\nu_r^*,\mu_r^*,\mu_b^*)$ in the $(1,2,3,4)$ ordering, with the same $q$-damping pattern.

The independent-depolarizing channel of Eq.~\eqref{eq:depol_p} damps the mixed-state concurrence much more rapidly than it damps the single-qubit inversion. The channel multiplies the entanglement signal by $q$ and, through the $\max(0,\cdot)$ of Eq.~\eqref{eq:wootters}, subtracts a $q$-independent constant from it. In the small-$f$ window the concurrence at the revival obeys
\begin{equation}
\mathcal{C}(\rho(\tau_p))
=\max\!\left(0,\;q(\tau_p)\frac{f}{R_b}
-\frac{1-q(\tau_p)}{2}\right)+O(f^3),
\label{eq:conc_revival_q}
\end{equation}
obtained by retaining the two dominant eigenvalues of $\rho\tilde\rho$ and discarding the two subleading ones. At the QFI-optimal working point the round-trip damping factor is $q(\tau_p)=e^{-\tau_p/T_2}=0.6050$, the pure-state value is $f/R_b=0.1400$, and the constant subtraction is $(1-q(\tau_p))/2=0.1975$. The right-hand side is therefore negative, and the exact mixed-state concurrence is
\begin{equation}
\mathcal{C}(\rho(\tau_p))=0.0000.
\label{eq:Cmixed_tp}
\end{equation}
The entanglement generated in the early evolution has been driven to zero by the time the revival arrives. The maximum of the mixed-state concurrence over the full trajectory occurs at early times, near $\tau\approx1.58$, where it reaches $\mathcal{C}\approx0.137$. By the half-revival it has decayed to $\mathcal{C}(\rho(\tau_p/2))=0.0413$, and by the first revival it is zero.

The same channel that damps the inversion also damps the entanglement. A two-qubit tomography at the QFI-optimal revival finds vanishing concurrence, while the joint state remains entangled at earlier times in the same evolution. Away from the QFI-optimal point, at the hardware-facing window $f\approx0.5$--$0.8$, the revival time is much shorter ($\tau_p\approx11$--$27$), the damping factor is close to unity, and the mixed-state concurrence at the revival is close to the pure-state value. The entanglement is therefore accessible at the larger-$f$ working points.

Two qualifications are stated explicitly. First, two-qubit state tomography requires many more projective shots per delay than a single-qubit $\sigma_{1z}$ measurement, so the per-shot concurrence information is compared with the per-shot information from a $\sigma_{1z}$ trace on the basis of total projective shots. Second, the Wootters concurrence computed from Eq.~\eqref{eq:rho_matrix} uses the independent-depolarizing channel of Eq.~\eqref{eq:depol_p}; under a different channel (pure $\sigma_z$ dephasing, amplitude damping, or a Lindblad form), the resulting density matrix differs and the concurrence changes numerically. The dependence on the channel choice is the same one that appears in Sec.~\ref{sec:dephasing} for the damped quantum Fisher information: the paper treats the dephasing phenomenologically, and the mixed-state concurrence inherits that treatment.

The corresponding mixed-state Fisher information is
\begin{equation}
F_C^{\rm conc,mix}(f,\tau)
=\frac{[\partial_f\mathcal{C}(\rho(\tau))]^2}
       {1-\mathcal{C}(\rho(\tau))^2},
\label{eq:FCconc_mixed}
\end{equation}
with $\mathcal{C}(\rho(\tau))$ from Eq.~\eqref{eq:wootters}. When $\mathcal{C}(\rho(\tau_p))=0$, the derivative $\partial_f\mathcal{C}(\rho(\tau_p))$ also vanishes at leading order, and the mixed-state Fisher information at the QFI-optimal revival is negligible.
\subsubsection{Complementarity relation}
For any pure joint state the concurrence and the reduced-state purity satisfy the complementarity identity $\mathcal{C}^2+\tan^2\varphi=1$, where $\tan\varphi$ is the degree of purity of the reduced atomic state \cite{Omolo2022b}. For the present clock the identity states that whenever the joint state is maximally entangled, the single-qubit reduced state is maximally mixed, and the $\sigma_{1z}$ signal has collapsed. The concurrence and the single-qubit purity are therefore two complementary windows onto the same underlying oscillation. The identity holds exactly at $q=1$ and is degraded at $q<1$ by the channel; the degradation is of order $(1-q)^2$ in the concurrence squared and is a quantitative measure of how much the mixed-state entanglement departs from the pure-state limit.
\begin{figure}[t]
\includegraphics[width=0.95\columnwidth]{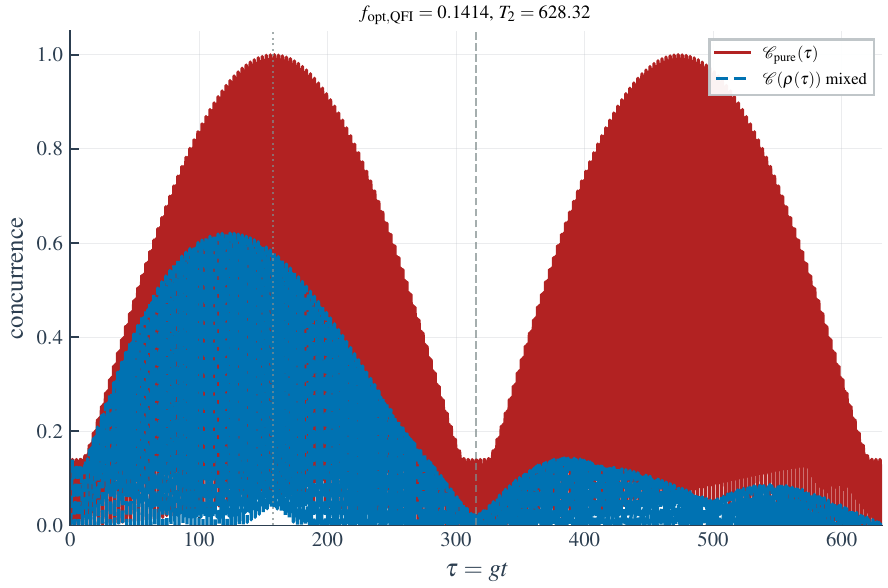}
\caption{Pure-state concurrence $\mathcal{C}_{\rm pure}(\tau)$ of Eq.~\eqref{eq:concurrence} (crimson solid) and mixed-state concurrence $\mathcal{C}(\rho(\tau))$ from Eq.~\eqref{eq:wootters} under the independent-depolarizing channel Eq.~\eqref{eq:depol_p} (blue dashed), evaluated at the QFI optimum $f_{\rm opt,QFI}=0.1414$ with $T_2=628.32$. Vertical dashed lines mark the first revival $\tau_p$ and its half-period. The pure-state concurrence revives on the $\tau_p$ timescale and reaches $\mathcal{C}_{\rm pure}(\tau_p)=0.1400$. The mixed-state concurrence peaks at early times ($\mathcal{C}\approx0.137$ near $\tau\approx1.58$), decays, and reaches $\mathcal{C}(\rho(\tau_p))=0.0000$ at the first revival. The degradation of the entanglement by the dephasing channel is essentially complete at the QFI-optimal working point.}
\label{fig:concurrence}
\end{figure}

\section{Sensing protocol}
\label{sec:sensing}
\subsection{Laboratory sequence}
(1) \textit{Reset.} Both qubits are prepared in $|g\rangle$, by relaxation or by active reset \cite{Krantz2019,Blais2021}.
(2) \textit{Equatorial rotation.} A resonant $\pi/2$ pulse is applied to each qubit \cite{Blais2021,Koch2007,Leibfried2003,Kienzler2015}. The resulting state is Eq.~\eqref{eq:psi0}.
(3) \textit{Free evolution.} The coupler that implements $\sigma_{1x}\sigma_{2y}$ is left on for a laboratory time $t=\tau/g$. A native $XX$ exchange $H^{XX}=\frac12\hbar\omega(\sigma_{1z}+\sigma_{2z})+\hbar g\,\sigma_{1x}\sigma_{2x}$ is locally equivalent to Eq.~\eqref{eq:H} after a $Z$ rotation on one qubit. With $U=\exp(-i\pi\sigma_{2z}/4)$ one has $U^\dagger(\sigma_{1x}\sigma_{2x})U=\sigma_{1x}\sigma_{2y}$. The isotropic $XY$ exchange is purely co-rotating and therefore generates no blue beat. In a tunable-coupler architecture the laboratory step is: apply the local rotation, park the coupler at the working bias for a time $t=\tau/g$, and measure qubit 1 \cite{Chen2014,Kjaergaard2020}. Residual $ZZ$ (the diagonal shift $\hbar\zeta|ee\rangle\langle ee|$, also called cross-Kerr below) is treated in Sec.~\ref{sec:f1}.
(4) \textit{Single-qubit readout.} Qubit 1 is measured in the $\sigma_z$ basis \cite{Blais2021,Wallraff2004,Leibfried2003}. The sequence is repeated to reconstruct $\sigma_{1z}(\tau)$ as a function of the delay. The inversion of either qubit carries the beat.
\subsection{Estimators of \texorpdfstring{$\tau_p$}{tau\_p}}
Four estimators convert a sampled trace $\sigma_{1z}(\tau_i)$ into a number $\tau_p$: envelope nodes, zero crossings, Fourier beat, and parametric fit. The parametric fit to Eq.~\eqref{eq:sigma1z} with $f$ as a free parameter, optionally multiplied by a phenomenological envelope $e^{-\tau/T_2}$, is the statistically efficient option once the noise model is known \cite{Paris2009,Helstrom1976}. Section~\ref{sec:fisher} supplies the quantum Cram\'er--Rao bound on $f$, the single-delay $F_C$, the trace-based information $F_C^{\rm tr}$, and the concurrence-based information $F_C^{\rm conc}$.
\subsection{Visibility-weighted SNR heuristic}
An interrogation that waits until $\tau_p\gg T_2$ collects a large formal derivative $d\tau_p/df$ and a vanishing signal. An interrogation that stops at $\tau_p\ll T_2$ keeps the contrast and forgoes sensitivity. The simplest function that encodes both tendencies is
\begin{equation}
\mathcal{V}(f)
=\left(\frac{d\tau_p}{df}\right)^2\exp(-2\tau_p/T_2).
\label{eq:V}
\end{equation}
The square of the derivative is the leading factor in a Gaussian error-propagation formula; the exponential is the square of the contrast, as appropriate for a variance. We call $\mathcal{V}(f)$ a visibility-weighted SNR heuristic. It makes the coherence trade-off visible in a single plot and is analytically tractable. The QFI-optimal working point, derived in Sec.~\ref{sec:qfi_opt}, is $f_{\rm opt,QFI}=\sqrt{4\pi/T_2}$ under the revival constraint; the maximizer of $\mathcal{V}(f)$, derived in Sec.~\ref{sec:proxy}, is different. The QFI-optimal point maximises distinguishability of neighbouring states at the revival; the heuristic maximiser identifies the most readable node of the inversion under the same contrast model.

\section{Results}
\label{sec:results}
\subsection{Revival-constrained QFI-optimal working point}
\label{sec:qfi_opt}
We consider the phenomenological damped QFI evaluated at the revival, $F_Q^{\rm d}(f,\tau_p(f))=F_Q(f,\tau_p(f))e^{-2\tau_p(f)/T_2}$, and ask which $f$ maximizes it. Throughout this section, QFI-optimal denotes this revival-constrained phenomenological stationary point. The interrogation time is tied to the revival, which is the natural constraint for the revival protocol. In the ultrastrong window $F_Q\simeq2f^2\tau^2$ (valid for $f\tau\gg1$), so
\begin{equation}
F_Q(f,\tau_p)\simeq\frac{8\pi^2}{f^2},\qquad f\ll1,
\end{equation}
and the damped QFI is
\begin{equation}
F_Q^{\rm d}(f)=F_Q(f,\tau_p)e^{-2\tau_p/T_2}
\simeq\frac{8\pi^2}{f^2}
\exp\left(-\frac{4\pi}{f^2T_2}\right).
\label{eq:FQd_small}
\end{equation}
Set $x=f^2$. Stationarity of $\ln F_Q^{\rm d}=-\ln x-4\pi/(xT_2)$ requires
\begin{equation}
\frac{1}{x}=\frac{4\pi}{x^2T_2},
\label{eq:qfi_stationarity}
\end{equation}
hence
\begin{equation}
f_{\rm opt,QFI}=\sqrt{\frac{4\pi}{T_2}},\qquad
\tau_p(f_{\rm opt,QFI})=\frac{T_2}{2}.
\label{eq:fopt_QFI}
\end{equation}
The revival-time entry is the small-$f$ approximation. For the dimensionless example below the exact period is $\tau_p=315.72$, and the ratio $\tau_p/T_2=0.5025$, within $0.5\%$ of the asymptotic value $\tfrac12$.

The same stationarity condition has a direct reading in waiting time. Substituting $\tau_p\simeq 2\pi/f^2$ into $F_Q(f,\tau_p)\simeq 8\pi^2/f^2$ gives $F_Q\simeq 4\pi\tau_p$: at the revival the undamped QFI grows linearly with interrogation time. The damped quantity is then $4\pi\tau_p\,e^{-2\tau_p/T_2}$, a product of a linear gain and an exponential contrast loss. Its maximum is at $\tau_p=T_2/2$, where the round-trip damping factor is exactly $e^{-1}$. Converting back through $\tau_p\simeq 2\pi/f^2$ recovers Eq.~\eqref{eq:fopt_QFI}. For the example $T_2=200\pi$ this is $f_{\rm opt,QFI}=1/\sqrt{50}\approx 0.1414$, which is a special case of $\sqrt{4\pi/T_2}$.

\begin{figure}[t]
\includegraphics[width=0.95\columnwidth]{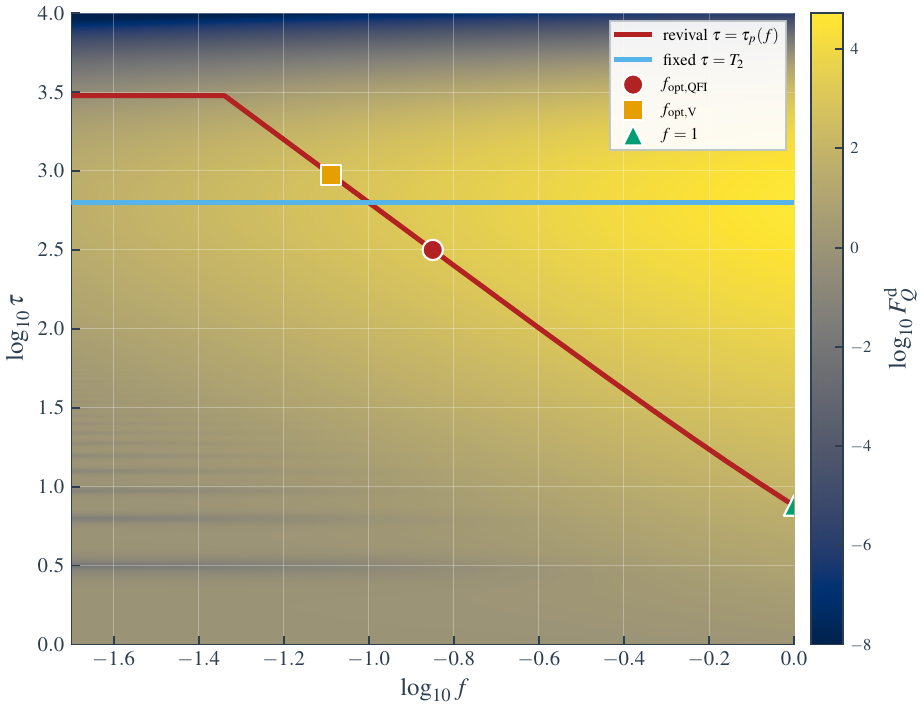}
\caption{Damped quantum Fisher information $F_Q^{\rm d}(f,\tau)=F_Q(f,\tau)e^{-2\tau/T_2}$ as a 2D contour over $(\log_{10}f,\log_{10}\tau)$ at $T_2=628.32$. The crimson curve is the revival locus $\tau=\tau_p(f)$; the sky-blue curve is the fixed-$\tau$ slice $\tau=T_2$. The circle marks the revival-constrained QFI-optimal point $f_{\rm opt,QFI}=\sqrt{4\pi/T_2}=0.1414$; the square marks the maximizer of the visibility-weighted heuristic $f_{\rm opt,\mathcal{V}}=2\sqrt{\pi/(3T_2)}=0.08165$; the triangle marks the frequency-dominated point $f=1$.}
\label{fig:FQ_contour}
\end{figure}

The point Eq.~\eqref{eq:fopt_QFI} is the stationary point under the revival constraint. For $f\tau\gg1$, $F_Q\simeq2f^2\tau^2/R_b^2$, so at fixed $f$ the factor $e^{-2\tau/T_2}$ is stationary near $\tau=T_2$. That statement is asymptotic, because Eq.~\eqref{eq:FQ} still contains bounded trigonometric terms. If $f$ is also free, $F_Q(f,T_2)\to2T_2^2$ as $f\to\infty$ and the damped QFI saturates at $2T_2^2e^{-2}$. There is therefore no finite-$f$ unrestricted optimum. The revival protocol occupies the locus $\tau=\tau_p(f)$. Equation~\eqref{eq:fopt_QFI} is the stationary point on that locus. Figure~\ref{fig:FQ_contour} shows both optima on the damped-QFI landscape, with the revival locus and the fixed-$\tau=T_2$ slice overlaid. The two optima are distinct features of the same surface.

The corresponding damped QFI at the revival is
\begin{equation}
F_Q^{\rm d}(f_{\rm opt,QFI})
\simeq\frac{2\pi T_2}{e},
\label{eq:FQd_opt}
\end{equation}
and the relative sensitivity is
\begin{equation}
\bigl|S_{\rm rel}(f_{\rm opt,QFI})\bigr|
\simeq\sqrt{\frac{T_2}{\pi}}.
\label{eq:Srel_opt}
\end{equation}
These are the revival-constrained scaling laws for this clock. They are collected in Table~\ref{tab:scaling}.
\begin{table*}[t]
\caption{Scaling laws at the revival-constrained QFI-optimal working point $f_{\rm opt,QFI}=\sqrt{4\pi/T_2}$. The third column indicates the identity used. The $\tau_p$, $|S_{\rm rel}|$, and $F_Q^{\rm d}$ entries are small-$f$ approximations; the exact value of $\tau_p$ at the dimensionless working point of Sec.~\ref{sec:workingpoint} differs by $0.5\%$.}
\centering
\begin{tabular}{l@{\hspace{1.2em}}ccc}
\toprule
Quantity & Value at QFI optimum & Origin \\
\midrule
$f_{\rm opt,QFI}$ & $\sqrt{4\pi/T_2}$ & $\partial_f(F_Q^{\rm d})=0$ \\
$\tau_p(f_{\rm opt,QFI})$ & $T_2/2$ (small-$f$) & $\tau_p\simeq2\pi/f^2$ \\
$|S_{\rm rel}(f_{\rm opt,QFI})|$ & $\sqrt{T_2/\pi}$ & $S_{\rm rel}\simeq-2/f$ \\
$F_Q^{\rm d}(f_{\rm opt,QFI})$ & $2\pi T_2/e$ & evaluate $F_Q^{\rm d}$ at optimum \\
\bottomrule
\end{tabular}
\label{tab:scaling}
\end{table*}
\subsection{The SNR heuristic and its maximizer}
\label{sec:proxy}
In the window $f\ll1$ the substitutions $\tau_p\simeq2\pi/f^2$ and $d\tau_p/df\simeq-4\pi/f^3$ convert Eq.~\eqref{eq:V} into
\begin{equation}
\mathcal{V}(f)\simeq\frac{16\pi^2}{f^6}
\exp\left(-\frac{4\pi}{f^2T_2}\right).
\label{eq:V_small}
\end{equation}
Set $x=f^2$ and consider $\ln\mathcal{V}=-3\ln x-4\pi/(xT_2)$ up to a constant. Stationarity gives $3/x=4\pi/(x^2T_2)$, hence
\begin{equation}
f_{\rm opt,\mathcal{V}}=2\sqrt{\frac{\pi}{3T_2}},\qquad
\tau_p(f_{\rm opt,\mathcal{V}})=\frac{3}{2}T_2.
\label{eq:fopt_heuristic}
\end{equation}
This is the maximizer of the SNR heuristic $\mathcal{V}(f)$. It differs from the QFI-optimal point Eq.~\eqref{eq:fopt_QFI} by a factor of $\sqrt{3}$ in $f$ and a factor of $3$ in $\tau_p$. For $T_2=628.32$ the heuristic maximizer is $f=0.08165$, $\tau_p=944.0$ (exact), while the QFI-optimal point is $f=0.1414$, $\tau_p=315.7$. The two points give single-shot damped bounds that differ by a factor of about $1.6$. The Fisher-optimal point is Eq.~\eqref{eq:fopt_QFI}.
\subsection{Trace-based working point and a circuit-QED example}
\label{sec:workingpoint}
We now evaluate the trace-based Fisher information Eq.~\eqref{eq:FCtr} at the dimensionless example $g/2\pi=10\,\mathrm{MHz}$, $T_2^{\rm phys}=10\,\mu\mathrm{s}$. Every numerical optimum in this section uses the fixed-$g$, varying-$\omega$ convention: $\omega$ is varied at fixed $g$, so $T_2=gT_2^{\rm phys}$ is independent of $f$. The dimensionless coherence time is
\begin{equation}
T_2=gT_2^{\rm phys}=2\pi\times10^7\times10^{-5}\simeq628.32.
\end{equation}
The revival-constrained QFI-optimal point is
\begin{equation}
f_{\rm opt,QFI}=0.1414,\qquad
\tau_p=315.72,\qquad
|S_{\rm rel}|=14.072.
\end{equation}
The damped single-time QFI at this point, evaluated at the revival $\tau=\tau_p$, is $F_Q^{\rm d}(f_{\rm opt,QFI},\tau_p)=1.431\times10^3$; the small-$f$ law $2\pi T_2/e$ evaluates to $1.452\times10^3$, within $1.5\%$. This is the revival-time evaluation; the unrestricted maximum over $\tau$ at the same $f$ is larger and sits at $\tau\approx T_2$. The single-shot bound at the revival is
\begin{equation}
\delta f\ge\frac{1}{\sqrt{F_Q^{\rm d}(\tau_p)}}=2.64\times10^{-2}.
\label{eq:CR_QFI_opt}
\end{equation}
The trace-based Fisher information with $M=1$ and $n=100$ uniformly spaced delays on $[0,\tau_p]$ is
\begin{equation}
F_C^{\rm tr}(f_{\rm opt,QFI})=1.758\times10^4,
\label{eq:FCtr_fopt}
\end{equation}
giving a single-measurement bound
\begin{equation}
\delta f\ge1/\sqrt{F_C^{\rm tr}(f_{\rm opt,QFI})}=7.54\times10^{-3}.
\label{eq:CR_trace_opt}
\end{equation}
Per shot, the trace contributes $F_C^{\rm tr}/n=176$ while the single-time QFI contributes $1.431\times10^3$, a factor of $8$ higher. One hundred single-time shots at the known $\tau_p$ therefore accumulate $1.431\times10^5$, eight times the information of one 100-delay trace. The single-time protocol requires that $\tau_p$ already be known. The revival protocol determines $\tau_p$ by locating the node of the envelope, so the trace is the measurement that is performed, and $F_C^{\rm tr}$ is the Fisher information of that measurement.

A one-percent node determination at this working point corresponds to
\begin{equation}
\delta f=\frac{0.01}{|S_{\rm rel}|}=\frac{0.01}{14.072}
=7.11\times10^{-4},
\end{equation}
and a relative uncertainty $\delta f/f=0.01/|fS_{\rm rel}|=0.50\%$. Matching the $1\%$ input requires
\begin{equation}
N\ge\left(\frac{2.64\times10^{-2}}{7.11\times10^{-4}}\right)^2
\simeq1.38\times10^3
\label{eq:N_QFI}
\end{equation}
shots if the information is extracted from a single-time damped QFI at $\tau_p$, or
\begin{equation}
N\ge\left(\frac{7.54\times10^{-3}}{7.11\times10^{-4}}\right)^2
\simeq1.13\times10^2
\label{eq:N_trace}
\end{equation}
full traces, each of $100$ shots, if the information is extracted from the sampled trace. The trace number is the relevant one for the revival protocol, and is an order of magnitude smaller in traces than the single-time number is in shots.
\begin{figure}[t]
\includegraphics[width=0.95\columnwidth]{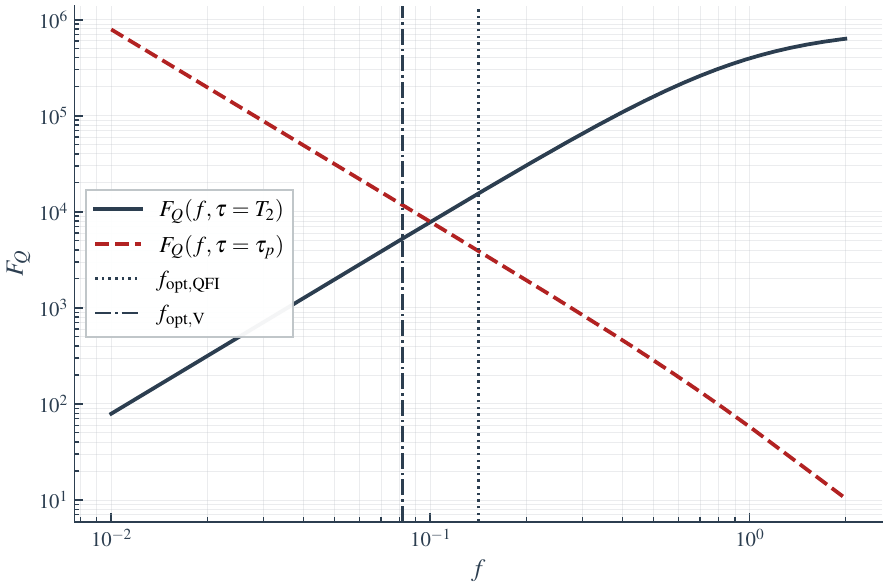}
\caption{Quantum Fisher information at fixed interrogation time $\tau=T_2$ (dark solid) and at the moving revival $\tau=\tau_p(f)$ (crimson dashed), for the dimensionless example $T_2\simeq628.3$ of Sec.~\ref{sec:workingpoint}. The dotted line is the revival-constrained QFI-optimal point $f_{\rm opt,QFI}=\sqrt{4\pi/T_2}=0.1414$; the dash-dotted line is the maximizer of the visibility-weighted heuristic $f_{\rm opt,\mathcal{V}}=2\sqrt{\pi/(3T_2)}=0.08165$. At fixed $\tau$ the information grows with $f$. At $\tau_p$ it grows with $1/f$. The revival-constrained point is the one with the tighter Cram\'er--Rao bound under the revival protocol.}
\label{fig:FQ_opt}
\end{figure}
\begin{figure}[t]
\includegraphics[width=0.95\columnwidth]{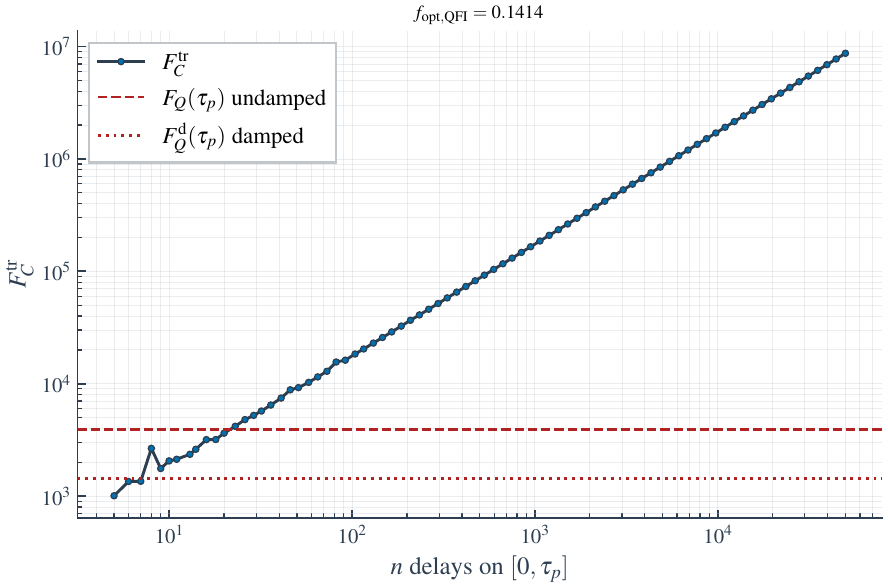}
\caption{Classical Fisher information $F_C^{\rm tr}$ of a damped inversion trace at $f=f_{\rm opt,QFI}=0.1414$, $T_2=628.32$, with $M=1$ projective shot at each of $n$ uniformly spaced delays on $[0,\tau_p]$. The crimson dashed line is the pure-state $F_Q(\tau_p)$; the crimson dotted line is the damped $F_Q^{\rm d}(\tau_p)$. Dense sampling of $\sigma_{1z}(\tau)$ collects a classical information of the same order as $F_Q(\tau_p)$.}
\label{fig:FC_trace}
\end{figure}
\subsection{Cross-Kerr trade-off and the hardware-facing window}
\label{sec:f1}
\begin{figure}[t]
\includegraphics[width=0.95\columnwidth]{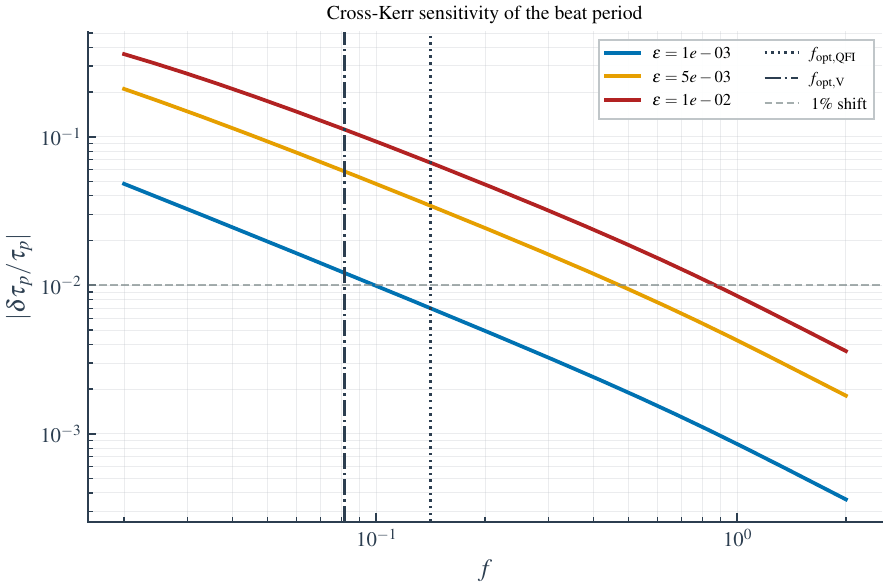}
\caption{Cross-Kerr sensitivity of the beat period. Each curve is $|\delta\tau_p/\tau_p|$ versus $f$ at fixed $\varepsilon$; the horizontal dashed line is a $1\%$ shift. The dotted vertical is the revival-constrained QFI-optimal point; the dash-dotted vertical is the maximizer of the visibility-weighted heuristic. The hardware-facing window $f\approx0.5$--$0.8$ is the band where a $1\%$ residual $ZZ$ shift is $1\%$ to $2\%$.}
\label{fig:cross_kerr_tradeoff}
\end{figure}

The QFI-optimal point $f_{\rm opt,QFI}=0.1414$ maximizes the revival-constrained damped Fisher information, but it is sensitive to a residual $ZZ$ shift at $\varepsilon=1\%$. Throughout this paper residual $ZZ$ and cross-Kerr mean the same one-sided diagonal term $\hbar\zeta|ee\rangle\langle ee|$, with $\varepsilon=\zeta/g$. In circuit QED this is the conditional-phase shift left by an always-on coupler. In the oscillator mapping it is a two-mode cross-Kerr between each qubit and its drive, distinct from the single-mode Kerr nonlinearity $\hbar K(a^\dagger a)^2$ of a nonlinear resonator. The term shifts only $|ee\rangle$ and replaces $f$ by $f+\varepsilon/2$ in the even gap:
\begin{equation}
\tau_p(\varepsilon)=\frac{\pi}{\sqrt{1+(f+\varepsilon/2)^2}-1}.
\label{eq:kerr}
\end{equation}
At $\varepsilon=0.01$ the relative period shift is $-11.2\%$ at $f=0.08165$, $-6.68\%$ at $f=0.1414$, $-3.2\%$ at $f=0.30$, $-1.9\%$ at $f=0.50$, $-1.1\%$ at $f=0.80$, and $-0.85\%$ at $f=1$. The shift at the QFI-optimal point itself is $-0.70\%$ at $\varepsilon=10^{-3}$, $-1.4\%$ at $\varepsilon=2\times10^{-3}$, $-3.4\%$ at $\varepsilon=5\times10^{-3}$, and $-6.7\%$ at $\varepsilon=10^{-2}$; the working point keeps a period shift below $2\%$ only for $\varepsilon\lesssim2\times10^{-3}$. The sensitivity at $\varepsilon=1\%$ is a consequence of the beat denominator $R_b-1\simeq f^2/2$. The leading relative shift is $\delta\tau_p/\tau_p\simeq-\varepsilon/f$, so a period shift of order $\eta$ requires $\varepsilon\lesssim\eta f$. At $f_{\rm opt,QFI}=0.1414$ the criterion for a $1\%$ shift is $\varepsilon\lesssim1.4\times10^{-3}$, consistent with the tabulated values above. Figure~\ref{fig:cross_kerr_tradeoff} shows the same information graphically: at $\varepsilon=10^{-2}$ the shift is $1.9\%$ at $f=0.5$ and $1.1\%$ at $f=0.8$, and it falls through $1\%$ near $f\approx0.88$.
\begin{table}[t]
\caption{Working-point trade-off at $T_2=628.32$. $F_Q^{\rm d}$ is the damped single-time QFI at the revival; $\delta f$ is the corresponding bound per projective shot; the cross-Kerr shift is the relative period shift at $\varepsilon=0.01$. The two recommended points are in bold: $f=0.14142$ (mathematical revival-constrained QFI optimum) and $f=0.80$ (hardware-facing window).}
\centering
\begin{tabular}{ccccc}
\toprule
$f$ & $\tau_p$ & $F_Q^{\rm d}$ & $\delta f$ & cross-Kerr shift \\
\midrule
$0.08165$ & $944.0$ & $584.8$ & $4.14\times10^{-2}$ & $-11.2\%$ \\
$\mathbf{0.14142}$ & $\mathbf{315.7}$ & $\mathbf{1.43\times10^3}$ & $\mathbf{2.64\times10^{-2}}$ & $\mathbf{-6.68\%}$ \\
$0.30$ & $71.35$ & $670.5$ & $3.86\times10^{-2}$ & $-3.2\%$ \\
$0.50$ & $26.62$ & $260.9$ & $6.19\times10^{-2}$ & $-1.9\%$ \\
$\mathbf{0.80}$ & $\mathbf{11.19}$ & $\mathbf{94.75}$ & $\mathbf{1.03\times10^{-1}}$ & $\mathbf{-1.1\%}$ \\
$1.00$ & $7.584$ & $56.39$ & $1.33\times10^{-1}$ & $-0.85\%$ \\
\bottomrule
\end{tabular}
\label{tab:working_points}
\end{table}
The framing is a two-dimensional trade-off in $(f,\varepsilon)$. Smaller $f$ amplifies both the Fisher information and the cross-Kerr shift; larger $f$ reduces both. The revival-constrained mathematical extremum is $f_{\rm opt,QFI}=0.1414$, which corresponds to $g/\omega = 1/f \simeq 7$ and requires a static cross-Kerr below roughly $0.2\%$ to keep the raw period shift below $1\%$. The interval $f\approx0.5$--$0.8$ is an illustrative cut on the $(f,\varepsilon)$ plane: at $\varepsilon=0.01$ the period shift there is $-1\%$ to $-2\%$, at a cost of a factor of $5$--$15$ in the single-time damped QFI relative to $f_{\rm opt,QFI}$. Table~\ref{tab:working_points} gives the numbers needed to draw a different cut.

A static $\varepsilon$ is a bias. Because the map $\tau_p(f+\varepsilon/2)$ is known, a one-time calibration of $\tau_p$ at a spectroscopy-determined $f$ absorbs a constant cross-Kerr into the fitted clock. A drifting $\varepsilon$ cannot be removed that way; that is the reason to prefer the larger-$f$ window even after calibration.

At $f=1$ the revival working point is $\tau_p=7.584$, $S_{\rm rel}=-1.707$, $F_Q(\tau_p)=57.77$, and contrast $e^{-\tau_p/T_2}=0.988$. The single-time damped QFI at $\tau=T_2$ is $F_Q^{\rm d}(1,T_2)=5.34\times10^4$, with single-shot bound $\delta f\ge4.33\times10^{-3}$, a factor of about $30$ tighter than the revival value at the same $f$. At $f=1$ the single-time QFI at $\tau=T_2$ is the better measurement; the revival clock at the same $f$ is cross-Kerr-robust but has much smaller Fisher information.
\subsection{Comparison with standard coupler calibration}
\label{sec:swap}
Swap spectroscopy and cross-resonance calibration in current transmon processors achieve $\delta g/g\sim10^{-3}$ per sequence \cite{Chen2014,Kjaergaard2020,Blais2021,Yan2018,Mundada2019}. The revival clock at $f=1$ with $n=100$ delays and one shot per delay gives $\delta f_{\rm trace}=6.0\times10^{-2}$ per trace, one to two orders of magnitude larger. At the revival-constrained point $f=0.1414$ the bound is $\delta f=7.54\times10^{-3}$ per $n=100$, $M=1$ trace ($10^2$ projective shots per trace). Reaching the $1\%$ node precision then requires $N\simeq1.13\times10^2$ traces, i.e.\ $1.13\times10^4$ projective shots. Those counts are larger than those of one pulsed calibration sequence. Swap spectroscopy remains the tighter estimator of $g$ when the coupler can be pulsed.

When the exchange is always on and the coupler bias cannot be varied independently of the qubit frequencies, pulsed sequences are unavailable \cite{Yoshinaga2021}. The revival clock then uses only free evolution and single-qubit readout. It is also a direct probe of the counter-rotating piece of the coupling, which swap spectroscopy does not isolate. When the coupler can be pulsed, swap spectroscopy remains the preferred estimator of $g$.

The Lamb-Dicke parameter $\eta$ is sometimes compared with $f$ because both are small dimensionless ratios that control the weight of a sideband. The sideband Hamiltonian of two ions driven by a M{\o}lmer-S{\o}rensen pair \cite{Molmer1999,Sorensen2000,Leibfried2003,Kienzler2015} differs from Eq.~\eqref{eq:H}. The range $\eta\sim0.1$--$0.3$ overlaps the range of $f$ in which $|S_{\rm rel}|$ is still of order ten, so the qualitative idea extends beyond superconducting circuits.
\subsection{Single-shot bounds at the recommended working points}
Table~\ref{tab:ramsey_compare} collects the single-shot bounds at $T_2=628.32$ for Ramsey, the revival QFI, the damped revival QFI, and the trace-based Fisher information. Every entry is labeled as damped or undamped.
\begin{table*}[t]
\caption{Bounds at $T_2=628.32$. The ``damped?'' column indicates whether the dephasing envelope $e^{-\tau/T_2}$ is included. Revival numbers use $f_{\rm opt,QFI}=0.14142$, the heuristic maximizer $f=0.08165$, or $f=1$. Ramsey estimates $f$ at known $g$; the revival at known $\omega$ estimates $g$. Trace rows are per $n$-delay trace with $M=1$, not per projective shot.}
\centering
\begin{tabular}{l@{\hspace{1.5em}}cccc}
\toprule
Protocol & wait & $\delta f$ & damped? & estimates $g$? \\
\midrule
Ramsey, one qubit & $T_2$ & $1.59\times10^{-3}$ & yes & no \\
Ramsey, two qubits & $T_2$ & $1.13\times10^{-3}$ & yes & no \\
Revival QFI, $f=0.08165$ & $944.0$ & $9.20\times10^{-3}$ & no & yes \\
Revival QFI damped, $f=0.08165$ & $944.0$ & $4.14\times10^{-2}$ & yes & yes \\
Trace $F_C^{\rm tr}$, $f=0.08165$ & $n=100$ & $8.72\times10^{-3}$ & yes & yes \\
Revival QFI damped, $f_{\rm opt,QFI}=0.14142$ & $315.7$ & $2.64\times10^{-2}$ & yes & yes \\
Trace $F_C^{\rm tr}$, $f_{\rm opt,QFI}=0.14142$ & $n=100$ & $7.54\times10^{-3}$ & yes & yes \\
Revival QFI, $f=1$ & $7.584$ & $1.32\times10^{-1}$ & no & yes \\
Trace $F_C^{\rm tr}$, $f=1$ & $n=100$ & $6.0\times10^{-2}$ & yes & yes \\
\bottomrule
\end{tabular}
\label{tab:ramsey_compare}
\end{table*}

\section{Discussion}
\label{sec:discussion}
\subsection{Relation to Ramsey spectroscopy}
A single-shot Ramsey estimate of the dimensionless frequency $f$, interrogated for a time $T_2$, has $F_Q^{\rm R}=\tau^2$ and a single-shot bound $\delta f_{\rm R}\ge1/T_2$ \cite{Ramsey1950,Itano1993,Degen2017}. Two independent qubits give $2\tau^2$. At $T_2=628.32$ this is $\delta f_{\rm R}\ge1.13\times10^{-3}$ per shot, more than an order of magnitude tighter than the revival single-shot bound $2.64\times10^{-2}$ at the QFI-optimal point. Driven refinements of Ramsey can tighten that bound further \cite{Hecht2025}. Ramsey remains the tighter estimator of $f$ when $g$ is known. The beat supplies a coupling meter: if $\omega$ is already known from spectroscopy, $F_Q(\tau_p)$ bounds $\delta g/g$ through Eq.~\eqref{eq:relCR}, whereas a Ramsey sequence on the same pair does not couple to $g$.
\subsection{Relation to Jaynes-Cummings revivals and to critical sensors}
Jaynes-Cummings collapse and revival \cite{Eberly1980,Wineland1996,Brune1996} encode the mean photon number of a coherent field in a revival time $t_r=2\pi\sqrt{\bar n}/g$. The present beat encodes $f=\omega/g$ in $\tau_p=\pi/(R_b-1)$. Both clocks are interference phenomena whose period depends on a square root. The JC revival is a multi-frequency interference over a Poisson ladder, whereas the two-qubit beat is a two-frequency interference inside a four-dimensional Hilbert space. The analytic simplicity of the two-qubit case requires that any quantum-optical thermometry arguments be re-derived for the present Hamiltonian.

Critical sensors based on the quantum Rabi or Dicke models \cite{Garbe2020,Ilias2022,Lv2026} use a gap closing, or a diverging susceptibility, near a finite-component quantum phase transition. Those protocols live in the same ultrastrong-coupling window $f\lesssim1$ that we use, and they can in principle reach super-SQL scaling with the number of atoms. They also require the system to be prepared near the critical point and to be read out in a basis that resolves the closing gap. The present protocol uses a product state, an inversion measurement, and a coupler that realises a blue-sideband term. It yields no $N$-qubit Heisenberg factor. The two-qubit beat is a minimal, analytically closed demonstration that residual counter-rotating detuning supplies a closed Cramér-Rao bound for a coupling parameter.
\subsection{Entanglement of the joint state}
The pure-state concurrence of the joint state is part of the complete description of the clock. The pure-state concurrence of Sec.~\ref{sec:entanglement} revives on the same $\tau_p$ timescale as the single-qubit inversion, because both are built from the same pair of carriers. Two observations follow. First, the entanglement is generated by the evolution from an equatorial product state; the measurement does not consume a prepared resource. This differs from the standard metrological use of entanglement, which prepares a squeezed or GHZ state and then consumes it. Second, the concurrence provides an independent diagnostic of the clock: a two-qubit tomography at a set of delays yields a second estimate of $\tau_p$ that can be compared with the estimate obtained from the single-qubit populations.

The mixed-state concurrence behaves differently at the recommended working point. The independent-depolarizing channel of Eq.~\eqref{eq:depol_p} drives the concurrence to zero at the QFI-optimal revival (Eq.~\eqref{eq:Cmixed_tp}), even though it is non-zero in the early evolution. The entanglement signal is multiplied by $q(\tau_p)=e^{-\tau_p/T_2}=0.605$ and reduced by the constant $(1-q)/2$, and at the QFI-optimal point the subtraction exceeds the signal. Two-qubit tomography at that working point therefore finds vanishing concurrence. The entanglement remains recoverable at the larger-$f$ end of the recommended window: at $f=0.8$ the revival time is $\tau_p=11.19$ (so $q\approx0.982$), the channel barely attenuates the concurrence, and the mixed-state concurrence at the revival is close to the pure-state value. The larger-$f$ working points have smaller Fisher information.

For a pure joint state the QFI is basis-independent, and the concurrence and the single-qubit inversion carry the same parameter information in principle. The concurrence supplies a practical independent observable that can be measured with a different experimental protocol and that cross-checks the clock in the early-time regime where the entanglement survives the dephasing. The complementarity relation $\mathcal{C}^2+\tan^2\varphi=1$ makes the relation between the two observables explicit: the concurrence and the single-qubit purity are complementary, and each is a different reading of the same underlying oscillation.
\subsection{Noise and dephasing}
The SNR heuristic $\mathcal{V}(f)$ and the damped QFI $F_Q^{\rm d}$ treat dephasing as a uniform exponential envelope $e^{-\tau/T_2}$. That factor is a phenomenological SNR contrast. $1/f$ flux noise in superconducting qubits is not of exponential form \cite{Ithier2005,Clerk2010,Krantz2019}. Replacing $e^{-\tau/T_2}$ by a stretched factor $e^{-(\tau/T_2)^\alpha}$ with $\alpha<1$ weights long interrogations more heavily and moves the working point upward, typically by a factor of order $\alpha^{-1/2}$ inside the same small-$f$ algebra. A quantitative $1/f$ treatment is device specific. Amplitude damping at rate $\Gamma_1=1/T_1$ transfers population out of the equatorial manifold and adds a second envelope. An isotropic Pauli $\sigma_{1z}\sigma_{2z}$ interaction shifts $|ee\rangle$ and $|gg\rangle$ equally and leaves $\tau_p$ unchanged to leading order. The residual circuit-QED $ZZ$ kept here is the one-sided shift $\hbar\zeta|ee\rangle\langle ee|$ of Sec.~\ref{sec:f1}; it changes $\tau_p$ through $f\to f+\varepsilon/2$ and belongs in the fit. Readout fidelity multiplies the measured inversion by a constant $\eta_{\rm ro}<1$. In the symmetric assignment-error case this reduces the Fisher information by $\eta_{\rm ro}^2$.

The convention used throughout the numerical examples is that $\omega$ is varied at fixed $g$, so $T_2=gT_2^{\rm phys}$ is independent of $f$. The conversion between $\delta f$ and a field error $\delta B$ then uses $\omega=\gamma B$ at fixed $g$. If instead $g$ is varied at fixed $\omega$, then $T_2\propto 1/f$ and the revival-constrained extremum moves upward in $f$; see Appendix~\ref{app:gvar}.

Counter-rotating terms can improve noisy frequency estimation in open spin-boson models \cite{ZhangWu2021}. The present clock is a closed two-qubit analogue of that observation: the blue-sideband piece that the rotating-wave approximation discards is the resource.

Sudden death and rebirth of entanglement, in the sense of Yu and Eberly \cite{Yu2004}, occur on the same timescale as the inversion beat. The mixed-state concurrence plotted in Fig.~\ref{fig:concurrence} illustrates one such event: a non-zero concurrence in the early evolution, followed by a vanishing concurrence at the first revival. The entanglement is present in the state for a window of time and absent at the point the clock is read. The concurrence is used here as an independent diagnostic of the clock in that window.

The residual blue-sideband detuning of a two-qubit interaction is a clean, tunable, analytically controlled clock. The clock can be operated at a revival-constrained working point that is known in closed form. The trace-based Fisher information quantifies the sampled inversion at that point, and the concurrence of the joint state revives on the same timescale in the early-time window where the dephasing has not yet driven it to zero.

\section{Conclusion}
\label{sec:conclusion}
Two qubits coupled by Eq.~\eqref{eq:H} carry a residual detuning $f=\omega/g$ that the rotating-wave approximation discards. The residual detuning is a consequence of the conserved parity Eq.~\eqref{eq:Pi}: the blue-sideband piece of the coupling is parity-violating and carries the $2\omega$ sum frequency, and it is unaffected by any tuning of the difference frequency. The envelope period $\tau_p=\pi/(R_b-1)$ of the equatorial inversion is Eq.~(35) of Ref.~\cite{Omolo2025}. Its logarithmic derivative is the identity
\begin{equation}
S_{\rm rel}=-\frac{1}{f}\left(1+\frac{1}{R_b}\right).
\end{equation}
The pure-state quantum Fisher information for the same parameter is Eq.~\eqref{eq:FQ}. At fixed interrogation time the exact $f\to0^+$ limit is $\mathcal{O}(1)$; the quadratic form $F_Q\simeq2f^2\tau^2$ holds only for $f\tau\gg1$. At the revival, $F_Q(\tau_p)\simeq8\pi^2/f^2$, and relative coupling calibration obeys $\delta g/g\gtrsim1/(2\pi\sqrt{2N})$ for $N$ coherent revival shots.

Balancing the revival-time derivative against dephasing in the phenomenological damped QFI $F_Q^{\rm d}=F_Qe^{-2\tau/T_2}$, under the revival constraint $\tau=\tau_p(f)$, gives the revival-constrained Fisher-optimal working point
\begin{equation}
\begin{aligned}
f_{\rm opt,QFI}&=\sqrt{\frac{4\pi}{T_2}},\\
\tau_p(f_{\rm opt,QFI})&=\frac{T_2}{2},\\
F_Q^{\rm d}(f_{\rm opt,QFI})&=\frac{2\pi T_2}{e},
\end{aligned}
\end{equation}
with the $\tau_p$ entry in the small-$f$ approximation. This is the stationary point under the revival constraint. If $f$ is also free the damped QFI saturates at $2T_2^2e^{-2}$ as $f\to\infty$. The SNR heuristic $\mathcal{V}(f)=(d\tau_p/df)^2e^{-2\tau_p/T_2}$ has a different maximizer, $2\sqrt{\pi/(3T_2)}$.

The pure-state concurrence of the joint state, $\mathcal{C}_{\rm pure}=2|\mu_b\nu_b-\mu_r\nu_r|$, revives on the same $\tau_p$ timescale as the single-qubit inversion and vanishes identically at $f=0$. At the QFI-optimal revival it reaches $\mathcal{C}_{\rm pure}(\tau_p)=0.1400$. Under the independent-depolarizing channel $p=1-e^{-\tau/T_2}$, the mixed-state concurrence is obtained from the Wootters formula and behaves differently: it peaks in the early evolution at $\mathcal{C}\approx0.137$ near $\tau\approx1.58$, decays through $\mathcal{C}(\rho(\tau_p/2))=0.0413$ at half revival, and reaches $\mathcal{C}(\rho(\tau_p))=0.0000$ at the first revival. The entanglement is present in the state during a window of the evolution and absent at the working point the clock is read. Two-qubit tomography at the QFI-optimal revival finds vanishing concurrence.

The dimensionless example $g/2\pi=10\,\mathrm{MHz}$, $T_2^{\rm phys}=10\,\mu\mathrm{s}$ gives $T_2=628.32$, $f_{\rm opt,QFI}=0.1414$, $\tau_p=315.72$, and a single-shot damped bound $\delta f\ge2.64\times10^{-2}$ at the revival. The sampled-trace Fisher information of a 100-delay inversion is $F_C^{\rm tr}=1.758\times10^4$, giving $\delta f\ge7.54\times10^{-3}$ per trace and requiring $N\simeq1.13\times10^2$ traces to match a one-percent node determination. Per shot, the trace is a factor of $8$ less efficient than the single-time damped QFI at $\tau_p$. The single-time protocol requires that $\tau_p$ already be known; the trace is the measurement performed when the node location is determined from the data. A one-percent cross-Kerr shifts $\tau_p$ by $-6.68\%$ at the QFI-optimal point and by $-0.85\%$ at $f=1$, motivating a hardware-facing window $f\approx0.5$--$0.8$, where the cross-Kerr shift is $-1\%$ to $-2\%$ at a cost of a factor of $5$--$15$ in Fisher information.

Standard swap spectroscopy achieves $\delta g/g\sim10^{-3}$ per sequence and remains the tighter estimator of $g$ when the coupler can be pulsed. The revival clock is a free-evolution probe for always-on couplers. A term that the rotating-wave approximation discards is a coupling clock with a closed Cram\'er--Rao bound. Natural continuations are a multi-qubit generalization of the beat, a derivation from a trapped-ion sideband Hamiltonian, and a device-specific treatment of $1/f$ noise and residual cross-Kerr.

\section*{Acknowledgments}

We thank Maseno University for support.

\appendix

\section{Beat revival from the amplitudes}
\label{app:beat}
From the amplitudes of Sec.~\ref{sec:model} one finds $Z_-(\tau)=\sin(2\tau)$ and $Z_+(\tau)=-R_b^{-1}\sin(2R_b\tau)$. Adding these and dividing by two reproduces Eq.~\eqref{eq:sigma1z}. The two carriers have frequencies $2$ and $2R_b$. Their difference $2(R_b-1)$ is the beat frequency. The associated envelope is Eq.~\eqref{eq:envelope}: it is a minimum at $\tau=0$ and at every integer multiple of $\tau_p=\pi/(R_b-1)$, and a maximum at the half-periods $\tau_p/2$.
\section{Derivatives of \texorpdfstring{$\tau_p$}{tau\_p}}
\label{app:deriv}
Let $R_b=\sqrt{1+f^2}$. Differentiating $\tau_p=\pi/(R_b-1)$ with respect to $f$ gives Eq.~\eqref{eq:dtau}. Dividing by $\tau_p$ and using $R_b^2-1=f^2$ gives Eq.~\eqref{eq:Srel}. A further differentiation produces Eq.~\eqref{eq:d2tau}. The small-$f$ reductions
\begin{equation}
\tau_p\simeq\frac{2\pi}{f^2},\qquad
\frac{d\tau_p}{df}\simeq-\frac{4\pi}{f^3},\qquad
\frac{d^2\tau_p}{df^2}\simeq\frac{12\pi}{f^4}
\end{equation}
follow by expanding $R_b=1+f^2/2-f^4/8+\cdots$ and retaining the leading power of $f$.
\section{Quantum Fisher information}
\label{app:FQ}
Write $\mu_b=C/2-S/(2R_b)-ifS/(2R_b)$ and $\nu_b=C/2+S/(2R_b)+ifS/(2R_b)$, with $C=\cos(R_b\tau)$ and $S=\sin(R_b\tau)$. The red amplitudes drop out of Eq.~\eqref{eq:FQ_def}. Differentiating with respect to $f$ uses $dR_b/df=f/R_b$ and $d(R_b\tau)/df=f\tau/R_b$. The two overlaps are
\begin{equation}
\langle\partial_f\psi|\partial_f\psi\rangle
=|\partial_f\mu_b|^2+|\partial_f\nu_b|^2
\end{equation}
and
\begin{equation}
\langle\psi|\partial_f\psi\rangle
=\mu_b^*\partial_f\mu_b+\nu_b^*\partial_f\nu_b.
\end{equation}
Explicitly, differentiating $\mu_b$ and $\nu_b$ gives
\begin{align}
\partial_f\mu_b &=
-\frac{f\tau}{2R_b}\sin(R_b\tau)
-\frac{f}{2R_b^3}\sin(R_b\tau)
+\frac{1}{2R_b}\partial_f S \nonumber \\
&\quad -\frac{if}{2R_b}\cos(R_b\tau)\partial_f(R_b\tau)
-\frac{if\tau}{2R_b}\cos(R_b\tau)\,\partial_f R_b,
\end{align}
and similarly for $\partial_f\nu_b$ with the appropriate sign changes. Combining these into Eq.~\eqref{eq:FQ_def}, using $C^2+S^2=1$ to eliminate the mixed terms, and simplifying the resulting polynomial in $C,S,f,\tau$ produces the numerator
\begin{equation}
f^2R_b^2\tau^2+\sin^2(R_b\tau)-\tfrac12\sin^4(R_b\tau)
\end{equation}
and the denominator $2R_b^4$. Multiplication by four is Eq.~\eqref{eq:FQ}. In the limit $f\to0^+$ at fixed $\tau$ one has $R_b=1$ and $F_Q=\sin^2\tau(2-\sin^2\tau)$, which is $\mathcal{O}(1)$. The $\tau^2$ term in the numerator is subleading in this limit; the correct asymptotic regime for $F_Q\simeq2f^2\tau^2$ is $f\tau\gg1$. Substituting $\tau_p\simeq2\pi/f^2$ yields Eq.~\eqref{eq:FQ_taup}. At the QFI-optimal point $f_{\rm opt,QFI}^2=4\pi/T_2$ the same substitution produces $F_Q(f_{\rm opt,QFI},\tau_p)\simeq2\pi T_2$.
\section{Small-\texorpdfstring{$f$}{f} maximizer of the SNR heuristic \texorpdfstring{$\mathcal{V}$}{V}}
\label{app:opt}
Substitute $\tau_p=2\pi/f^2$ and $d\tau_p/df=-4\pi/f^3$ into Eq.~\eqref{eq:V}. With $x=f^2$,
\begin{equation}
\ln\mathcal{V}=-3\ln x-\frac{4\pi}{xT_2}+\mathrm{const}.
\end{equation}
The stationary point $3/x=4\pi/(x^2T_2)$ is $x=4\pi/(3T_2)$, which is Eq.~\eqref{eq:fopt_heuristic}. Then $\tau_p=2\pi/x=3T_2/2$. The exponent equals $-3$ at that point, and
\begin{equation}
\mathcal{V}_{\max}
=\frac{16\pi^2}{(4\pi/(3T_2))^3}e^{-3}
=\frac{27}{4\pi e^3}T_2^3.
\end{equation}
This is the maximizer of the SNR heuristic.
\section{Local equivalence to \texorpdfstring{$XX$}{XX}}
\label{app:map}
Let $U=\exp(-i\pi\sigma_{2z}/4)$. The adjoint action on qubit 2 is a $\pi/2$ rotation about $z$, $U^\dagger\sigma_{2x}U=-\sigma_{2y}$, $U^\dagger\sigma_{2y}U=\sigma_{2x}$. Conjugation of $\sigma_{1x}\sigma_{2x}$ therefore yields $-\sigma_{1x}\sigma_{2y}$. The free Hamiltonian is invariant. Hence $H^{xx}$ and $H^{xy}$ are locally equivalent. The spectrum, the value of $R_b$, and the period $\tau_p(f)$ do not change. The equatorial preparation must be rotated with $U$: the state $|+\rangle_1|+\rangle_2$ of the $xy$ protocol is $U|+\rangle_1|y_+\rangle_2$ in the $xx$ frame, with $|y_+\rangle=(|g\rangle+i|e\rangle)/\sqrt{2}$. The isotropic $XY$ exchange is purely co-rotating and generates no blue carrier. Residual cross-Kerr is invariant under $U$ and remains after the map.
\section{Fixed-\texorpdfstring{$\omega$}{omega} convention}
\label{app:gvar}
The main text holds $g$ fixed and varies $\omega$, so the dimensionless coherence budget $T_2=gT_2^{\rm phys}$ is independent of $f$. If instead $g$ is the control knob at fixed $\omega$, then $T_2(f)=T_2^{(\omega)}/f$ with $T_2^{(\omega)}=\omega T_2^{\rm phys}$ fixed. In the small-$f$ revival window, $\tau_p\simeq 2\pi/f^2$ and
\begin{equation}
\frac{\tau_p}{T_2(f)}\simeq\frac{2\pi}{f\,T_2^{(\omega)}}.
\end{equation}
The damped revival QFI then carries the exponent $-4\pi/(f T_2^{(\omega)})$, which becomes more severe as $f$ decreases. The revival-constrained stationary point therefore moves to larger $f$ than Eq.~\eqref{eq:fopt_QFI} of the main text. All numerical examples use the fixed-$g$ convention.

\bibliographystyle{apsrev4-2}
%\bibliographystyle{unsrtnat}
%\bibliography{../../bib/light_matter_interaction}

%apsrev4-2.bst 2019-01-14 (MD) hand-edited version of apsrev4-1.bst
%Control: key (0)
%Control: author (72) initials jnrlst
%Control: editor formatted (1) identically to author
%Control: production of article title (-1) disabled
%Control: page (0) single
%Control: year (1) truncated
%Control: production of eprint (0) enabled
%

\end{document}